\documentclass[aps,prl,twocolumn,10pt,amsmath,amssymb,floatfix]{revtex4-2}

\usepackage{amsthm}
\usepackage{mathtools}
\usepackage{xcolor}
\usepackage{tikz}
\usetikzlibrary{arrows.meta,positioning,calc,decorations.markings}
\usepackage{pgfplots}
\pgfplotsset{compat=1.18}
\usepackage[colorlinks=true,linkcolor=blue!65!black,citecolor=blue!65!black,urlcolor=blue!65!black]{hyperref}

\newtheorem{theorem}{Theorem}

\newcommand{\Tr}{\operatorname{Tr}}
\newcommand{\supp}{\operatorname{supp}}
\newcommand{\spec}{\operatorname{spec}}
\newcommand{\rank}{\operatorname{rank}}
\newcommand{\Ad}{\operatorname{Ad}}
\newcommand{\Fix}{\operatorname{Fix}}
\newcommand{\Stab}{\operatorname{Stab}}
\newcommand{\Dtr}{D_{\mathrm{tr}}}
\newcommand{\TO}{\mathrm{TO}}
\newcommand{\ket}[1]{\lvert #1 \rangle}
\newcommand{\bra}[1]{\langle #1 \rvert}
\newcommand{\ketbra}[2]{\lvert #1 \rangle\langle #2 \rvert}
\newcommand{\HH}{\mathcal{H}}
\newcommand{\BB}{\mathcal{B}}
\newcommand{\RR}{\mathbb{R}}
\newcommand{\ZZ}{\mathbb{Z}}

\begin{document}

\title{Exact Catalysts Preserve Residual Symmetries}

\author{Shixuan Lai}

\author{Da-Jian Zhang}
\affiliation{School of Physics, Shandong University, Jinan 250100, China}

\date{December 18, 2026}

\begin{abstract}
Correlated catalysts returning to their exact marginal state collapse incoherent thermal laws to free energy alone for approximate conversion and can amplify quantum coherence arbitrarily, seemingly restoring a single free-energy second law. We prove that any finite exact-return covariant catalyst preserves every residual symmetry---including discrete subgroups---in the identity component $G^\circ$ of a compact Lie group, whereas symmetries outside $G^\circ$ can be broken. For time translations, this resolves the integer Bohr-mode conjecture of Shiraishi and Takagi [Phys. Rev. Lett. 132, 180202 (2024)], showing that free-energy-allowed conversions violating this mode-group constraint can incur trace-distance errors approaching $1$ as the number of distinct energy levels grows. Combined with finite-bath thermal operations, this yields complete conversion laws across arbitrary-precision, full-rank exact, and zero-dissipation regimes, and quantifies the cost of forbidding correlations or allowing return error.
\end{abstract}

\maketitle

\textit{Introduction.}---At fixed inverse temperature $\beta$ and without an external work source, macroscopic thermodynamics reduces state convertibility to a single inequality: the nonequilibrium free energy $F_\beta(\rho)=\Tr(\rho H_S)-\beta^{-1}S(\rho)$ cannot increase. Whether this single second law survives at the microscopic quantum scale---where states carry coherence across energy levels---is a central question of quantum thermodynamics~\cite{Janzing2000,Brandao2013,Horodecki2013,Lostaglio2019,LipkaBartosik2024}. Its standard physical model is the class of \emph{thermal operations} ($\TO$), generated by coupling a system $S$ to a finite Gibbs bath $B$ via an energy-conserving unitary~\cite{Janzing2000,Brandao2013,Horodecki2013}. Strict energy conservation together with stationarity of the Gibbs bath rules out hidden work sources and external clocks, enforcing time-translation covariance~\cite{MarvianSpekkens2014,Cwiklinski2015,Lostaglio2015,Gour2018}.

At the microscopic scale, free energy alone no longer suffices. Even for energy-incoherent states ($[\rho,H_S]=0$), convertibility requires thermo-majorization inequalities without a catalyst~\cite{Horodecki2013} and infinitely many R\'enyi free energies when an auxiliary catalyst $C$ must return strictly factorized from $S$~\cite{Brandao2015}. Yet relaxing strict factorization to \emph{correlated catalysis}---requiring only that the catalyst's marginal state return unchanged so it can be reused with the next independent input---collapses all incoherent laws back to $F_\beta$ alone for arbitrary-precision conversion~\cite{Muller2018,Boes2019,ShiraishiSagawa2021,Wilming2021}. Remarkably, even though coherence cannot be broadcast onto an incoherent ancilla~\cite{LostaglioMuller2019,MarvianSpekkens2019}, catalytic resources unlock coherence manipulation~\cite{Aberg2014,Korzekwa2016,LipkaBartosikSkrzypczyk2021}, and correlated catalysts under time-translation-covariant operations can amplify arbitrarily weak coherence~\cite{TakagiShiraishi2022,ShiraishiTakagi2024,Kondra2024}. Recent breakthroughs recovered free-energy sufficiency for arbitrary-precision conversions under covariant Gibbs-preserving maps (for commensurate energy gaps and sources generating all Bohr frequencies)~\cite{Shiraishi2025}, and---assuming integer Bohr-mode inclusion---under thermal operations using a semi-infinite reference ladder~\cite{ShiraishiTakagi2025}.

\begin{figure*}[t]
\centering
\begin{tikzpicture}[>=Stealth, font=\scriptsize]

\begin{scope}[xshift=0cm]
  \draw[rounded corners=4pt, fill=blue!3, draw=blue!25] (-0.25,-0.25) rectangle (5.60,3.45);
  \node[anchor=west, font=\scriptsize\bfseries, text=blue!60!black] at (-0.12,3.20) {(a) Period locking \& no-mixing};

  \draw[thick, black!75] (0.28,0.78) -- (1.02,0.78) node[left, xshift=-0.76cm, font=\tiny] {$\ket{0}$};
  \draw[thick, black!75] (0.28,1.50) -- (1.02,1.50) node[left, xshift=-0.76cm, font=\tiny] {$\ket{1}$};
  \draw[thick, black!75] (0.28,2.22) -- (1.02,2.22) node[left, xshift=-0.76cm, font=\tiny] {$\ket{2}$};
  \draw[<->, thick, blue!75!black] (0.50,0.84) -- (0.50,2.16);
  \node[font=\tiny, text=blue!75!black, rotate=90] at (0.36,1.50) {$|\omega|\!=\!2$};
  \draw[<->, thick, dashed, red!75!black] (0.86,0.84) -- (0.86,1.44);
  \node[font=\tiny, text=red!75!black, anchor=west, inner sep=1pt] at (0.93,1.14) {$|\omega|\!=\!1$};
  \node[font=\tiny, text=red!75!black] at (0.86,1.14) {$\times$};

  \draw[thick, black!70] (2.06,1.68) circle (0.50cm);
  \fill[blue!75!black] (2.56,1.68) circle (1.6pt) node[right, font=\tiny, inner sep=1.5pt] {$0$};
  \fill[blue!75!black] (1.56,1.68) circle (1.6pt) node[left, font=\tiny, inner sep=1.5pt] {$\pi$};
  \draw[->, thick, blue!75!black] (2.51,1.88) arc[start angle=22, end angle=158, radius=0.50cm];
  \node[font=\tiny, text=blue!75!black] at (2.06,2.36) {$e^{-i\pi H_S}$ ($\ZZ_2$)};
  \node[font=\tiny, align=center] at (1.64,0.22) {Even gaps ($2\ZZ$): \textbf{\color{teal!70!black}ALLOWED}\\Odd gaps ($2\ZZ\!+\!1$): \textbf{\color{red!75!black}FORBIDDEN}};

  \draw[rounded corners=3pt, fill=teal!10, draw=teal!60!black, thick] (3.30,1.98) rectangle (5.42,2.78);
  \node[font=\scriptsize, text=teal!60!black] at (4.36,2.38) {Sector $R_1$ ($P_1$)};
  \draw[rounded corners=3pt, fill=orange!10, draw=orange!70!black, thick] (3.30,0.62) rectangle (5.42,1.42);
  \node[font=\scriptsize, text=orange!70!black] at (4.36,1.02) {Sector $R_2$ ($P_2$)};

  \draw[->, thick, red!75!black] (3.78,1.95) -- (3.78,1.45);
  \node[font=\tiny, text=red!75!black, fill=blue!3, inner sep=0.5pt] at (3.78,1.70) {$\boldsymbol{\times}$};
  \node[font=\tiny, text=red!75!black, left, inner sep=1.5pt] at (3.68,1.70) {$G^\circ$};

  \draw[->, thick, dashed, violet!75!black] (4.55,1.95) -- (4.55,1.45);
  \node[font=\tiny, text=violet!75!black, right, inner sep=1.5pt] at (4.60,1.70) {$G\!\setminus\!G^\circ$};
  \node[font=\tiny, text=black!75, align=center] at (4.36,0.18) {$P_j U_C(g) P_k = 0$\\($j\neq k,\ g\in G^\circ$)};
\end{scope}

\begin{scope}[xshift=5.88cm]
  \draw[rounded corners=4pt, fill=teal!3, draw=teal!30] (-0.25,-0.25) rectangle (5.60,3.45);
  \node[anchor=west, font=\scriptsize\bfseries, text=teal!60!black] at (-0.12,3.20) {(b) Finite-bath classification (Thm.\ 2)};

  \fill[teal!14] (0.55,0.60) -- (5.05,0.60) -- (5.05,2.65) -- (0.55,2.65) -- cycle;
  \draw[ultra thick, blue!75!black] (0.55,0.60) -- (0.55,2.65);
  \draw[very thick, dashed, red!75!black] (0.55,2.65) -- (5.05,2.65) -- (5.05,0.60) -- (0.55,0.60);

  \draw[->, black!70] (0.65,0.22) -- (4.95,0.22);
  \node[font=\tiny, fill=teal!3, inner sep=1pt] at (2.80,0.22) {Free-energy drop $F_\beta(\rho)-F_\beta(\sigma) > 0$};

  \node[font=\tiny, text=blue!75!black, rotate=90, anchor=south] at (0.48,1.62) {Equal $F_\beta$: exact orbit};

  \node[font=\tiny, text=red!75!black, fill=teal!3, inner sep=1pt] at (2.82,2.80) {Rank-deficient: nec.\ $\Stab_{G^\circ}(P_\rho)\!\subseteq\!\Stab_{G^\circ}(P_\sigma)$};

  \coordinate (v1) at (2.22,1.34);
  \coordinate (v2) at (3.64,1.24);
  \coordinate (v3) at (2.92,2.14);
  \coordinate (sig) at (2.90,1.58);
  \fill[orange!25, draw=orange!80!black, thick] (v1) -- (v2) -- (v3) -- cycle;
  \fill[orange!80!black] (v1) circle (1.5pt) node[left, font=\tiny, inner sep=1.5pt] {$\omega_S^{(1)}$};
  \fill[orange!80!black] (v2) circle (1.5pt) node[right, font=\tiny, inner sep=1.5pt] {$\omega_S^{(2)}$};
  \fill[orange!80!black] (v3) circle (1.5pt) node[above, font=\tiny, inner sep=1pt] {$\omega_S^{(3)}$};
  \fill[black] (sig) circle (1.8pt);
  \node[font=\tiny, fill=orange!25, inner sep=0.4pt] at (2.90,1.39) {$\sigma\!>\!0$};

  \node[font=\tiny, text=teal!65!black, align=left] at (1.48,2.14) {\textbf{Full-rank bulk}\\Exact iff:\\$C(\sigma)\!\subseteq\!C(\rho)$};
  \node[font=\tiny, text=black!80, align=center] at (4.34,2.08) {Direct sum\\$c\!=\!\bigoplus_j p_j c_j$};
  \draw[->, thin, black!70] (3.92,1.88) -- (3.04,1.67);
  \node[font=\tiny, text=black!75] at (2.82,0.80) {Closure: $F_\beta(\sigma)\!\le\!F_\beta(\rho)$ \& $C(\sigma)\!\subseteq\!C(\rho)$};
\end{scope}

\begin{scope}[xshift=11.76cm]
  \draw[rounded corners=4pt, fill=purple!3, draw=purple!25] (-0.25,-0.25) rectangle (5.55,3.45);
  \node[anchor=west, font=\scriptsize\bfseries, text=purple!65!black] at (-0.12,3.20) {(c) Loop-phase rigidity (Thm.\ 2(3))};

  \coordinate (a0) at (0.35,1.32);
  \coordinate (a1) at (1.95,1.32);
  \coordinate (a2) at (1.15,2.48);
  \draw[thick, blue!75!black, postaction={decorate}, decoration={markings, mark=at position 0.55 with {\arrow{>}}}] (a0) -- (a1);
  \draw[thick, blue!75!black, postaction={decorate}, decoration={markings, mark=at position 0.55 with {\arrow{>}}}] (a1) -- (a2);
  \draw[thick, blue!75!black, postaction={decorate}, decoration={markings, mark=at position 0.55 with {\arrow{>}}}] (a2) -- (a0);
  \fill[blue!75!black] (a0) circle (1.8pt) node[below left, font=\tiny] {$0$};
  \fill[blue!75!black] (a1) circle (1.8pt) node[below right, font=\tiny] {$1$};
  \fill[blue!75!black] (a2) circle (1.8pt) node[above, font=\tiny] {$2$};
  \node[font=\tiny, text=blue!75!black] at (1.15,1.76) {$+i\tau^3$};
  \node[font=\scriptsize, text=blue!75!black] at (1.15,0.95) {$\rho$};

  \coordinate (b0) at (3.35,1.32);
  \coordinate (b1) at (4.95,1.32);
  \coordinate (b2) at (4.15,2.48);
  \draw[thick, purple!75!black, postaction={decorate}, decoration={markings, mark=at position 0.55 with {\arrow{>}}}] (b0) -- (b1);
  \draw[thick, purple!75!black, postaction={decorate}, decoration={markings, mark=at position 0.55 with {\arrow{>}}}] (b1) -- (b2);
  \draw[thick, purple!75!black, postaction={decorate}, decoration={markings, mark=at position 0.55 with {\arrow{>}}}] (b2) -- (b0);
  \fill[purple!75!black] (b0) circle (1.8pt) node[below left, font=\tiny] {$0$};
  \fill[purple!75!black] (b1) circle (1.8pt) node[below right, font=\tiny] {$1$};
  \fill[purple!75!black] (b2) circle (1.8pt) node[above, font=\tiny] {$2$};
  \node[font=\tiny, text=purple!75!black] at (4.15,1.76) {$-i\tau^3$};
  \node[font=\scriptsize, text=purple!75!black] at (4.15,0.95) {$\rho^{\mathsf T}$};

  \draw[<->, thick, teal!70!black] (2.10,2.05) -- (3.20,2.05);
  \node[font=\tiny, text=teal!70!black, above] at (2.65,2.05) {arb.\ prec.};
  \draw[<->, thick, red!75!black] (2.10,1.58) -- (3.20,1.58);
  \node[font=\tiny, text=red!75!black, fill=purple!3, inner sep=0.5pt] at (2.65,1.58) {$\boldsymbol{\times}$};
  \node[font=\tiny, text=red!75!black, below] at (2.65,1.48) {exact};

  \node[font=\tiny, text=black!80, align=center] at (2.65,0.26) {Same invariant stats on 1--2 copies;\\first invariant signal on 3 copies};
\end{scope}

\end{tikzpicture}
\caption{Exact-return catalysis. (a) Residual symmetry locking (Theorem~\ref{thm:int-mode}): a source with half-period $\ZZ_2$ symmetry ($C(\rho)=2\ZZ$) remains invariant under the shift $t=\pi$ and cannot acquire odd-gap coherence ($2\ZZ+1$, generating $\ZZ$) because symmetries $g\in G^\circ$ cannot mix distinct central sectors $R_j$ of the stationary catalyst space ($P_j U_C(g) P_k=0$ for $j\neq k,\ g\in G^\circ$), whereas disconnected symmetries $G\setminus G^\circ$ can hop across sectors. (b) Schematic classification of finite-bath convertibility (Theorem~\ref{thm:master-cc}): any full-rank target $\sigma>0$ with $F_\beta(\rho)>F_\beta(\sigma)$ and $C(\sigma)\subseteq C(\rho)$ lies inside a simplex of finite-bath outputs mixed via a direct-sum catalyst $c=\bigoplus_j p_j c_j$; exact conversion on the equal-free-energy boundary requires energy-preserving unitary equivalence, and the rank-deficient rim carries the necessary support-stabilizer test Eq.~\eqref{eq:supp-stab}. (c) Zero-dissipation chirality (Theorem~\ref{thm:master-cc}(3)): with a common loop orientation $0\to 1\to 2\to 0$, $\rho$ and $\rho^{\mathsf T}$ yield opposite Bargmann products $\pm i\tau^3$; they are mutually approachable to arbitrary precision and share identical energy-invariant statistics on 1 or 2 copies, yet exact conversion fails in both directions while the 3-copy observable $Y$ separates them via expectations $\pm\tau^3$.}
\label{fig:overview}
\end{figure*}
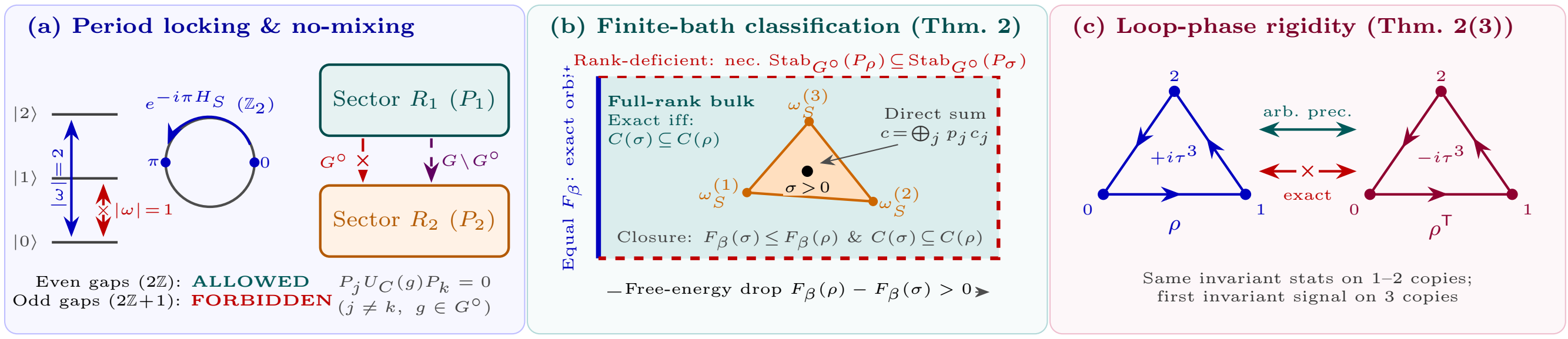

Yet a sharp paradox remained. Consider a qutrit with $H_S=\mathrm{diag}(0,1,2)$ prepared in $\ket{\psi}=(\ket{0}+\ket{2})/\sqrt{2}$ [Fig.~\ref{fig:overview}(a)]. Its time evolution repeats after a half period $t=\pi$, leaving it invariant under the discrete $\ZZ_2$ shift $e^{-i\pi H_S}$ (Bohr frequencies in $2\ZZ$), whereas a target with $\ketbra{0}{1}$ coherence has full period $2\pi$ (generating $\ZZ$). Local infinitesimal monotones such as quantum Fisher information do not determine the finite shifts stabilizing a state~\cite{MarvianSpekkens2014,ShiraishiTakagi2024}, and Shiraishi and Takagi~\cite{ShiraishiTakagi2024} ruled out only frequencies outside the \emph{rational} span of the source's Bohr frequencies (which fails to distinguish $2\ZZ$ from $\ZZ$), leaving necessity of the \emph{integer} Bohr-mode group as an open conjecture (cf.\ also Ref.~\cite{TakagiShiraishi2022}). These gaps point to two fundamental questions: (i)~Which symmetries---including discrete residual symmetries---survive exact-return catalysis unconditionally? (ii)~Once they are accounted for, do free-energy laws survive for exact conversions using finite heat baths, or do new obstructions emerge at zero dissipation and on rank-deficient boundaries~\cite{ScharlauMuller2018}?

In this Letter, we answer both questions for arbitrary finite-dimensional Hamiltonians and $\beta\in(0,\infty)$. First, we prove that exact-return catalysts preserve every residual symmetry in the identity component $G^\circ$ of any compact Lie group, while showing that $G^\circ$ is a sharp boundary. For time translations, this resolves the integer Bohr-mode conjecture: free-energy-allowed conversions violating integer Bohr-mode inclusion can incur unavoidable trace-distance errors approaching $1-\frac{1}{m-1}$ on every spectrum with $m\ge 3$ distinct energies (and $1$ as $m\to\infty$). Second, combining this obstruction with a direct finite-bath multi-copy construction that avoids infinite heat baths yields complete necessary and sufficient conversion laws across arbitrary-precision, full-rank exact, and equal-free-energy regimes, alongside an independent support-stabilizer obstruction on rank-deficient boundaries [Fig.~\ref{fig:overview}(b)--(c)]. Finally, we show that full-rank exact marginal conversion admits arbitrarily small residual correlations, whereas forbidding correlations can incur a trace-distance error approaching $1-1/m\to 1$; we prove inverse-square lower bounds on residual correlations in catalyst dimension and energy bandwidth, and establish persistence of the Bohr-mode obstruction at fixed catalyst dimension as the return error vanishes.

\textit{Setup.}---Consider a $d$-dimensional system $S$ with Hamiltonian $H_S=\sum_{i=1}^m E_i\Pi_i$ ($m$ distinct eigenvalues $E_i$), inverse temperature $\beta\in(0,\infty)$, and Gibbs state $\gamma_S\propto e^{-\beta H_S}$. Entropies use natural logarithms: $S(\rho)=-\Tr(\rho\ln\rho)$ and $D(X\|Y)=\Tr[X(\ln X-\ln Y)]$ ($+\infty$ if $\supp X\not\subseteq\supp Y$), so $\beta[F_\beta(\rho)-F_\beta(\gamma_S)]=D(\rho\|\gamma_S)$. A quantum channel $\Phi$ on $S$ is a \emph{finite-bath thermal operation} ($\Phi\in\TO$) if $\Phi(\rho)=\Tr_B[U(\rho\otimes\gamma_B)U^\dagger]$ for some finite bath $(B,H_B,\gamma_B)$ and energy-conserving unitary $[U,H_S+H_B]=0$. A conversion $\rho\to\sigma$ is achieved by \emph{exact correlated catalysis} if there exist a finite catalyst $(C,H_C,c)$ and $\Phi\in\TO$ on $SC$ yielding $\omega_{SC}=\Phi(\rho\otimes c)$ with $\omega_S=\sigma$ and exact marginal return $\omega_C=c$. It holds to \emph{arbitrary precision} if for every $\varepsilon>0$ there exist finite $(C,H_C,c,B,U)$ with exact return $\omega_C=c$ and $\Dtr(\omega_S,\sigma)\le\varepsilon$ (where $\Dtr(X,Y)=\frac{1}{2}\|X-Y\|_1\in[0,1]$ is the trace distance). A \emph{product-return} (strictly uncorrelated) catalytic protocol outputs $\omega_{SC}=\sigma'\otimes c$, with error $\Dtr(\sigma',\sigma)$ relative to a target $\sigma$; exact conversion requires $\sigma'=\sigma$. Decomposing $\rho=\sum_\omega\rho^{(\omega)}$ into Bohr modes $[H_S,\rho^{(\omega)}]=\omega\rho^{(\omega)}$, the \emph{integer Bohr-mode group} $C(\rho)\subseteq\RR$ is the additive subgroup generated over $\ZZ$ by all $\omega\neq 0$ with $\rho^{(\omega)}\neq 0$ ($C(\rho)=\{0\}$ when $[\rho,H_S]=0$).

\textit{Residual symmetry preservation and integer Bohr modes.}---Our first main result establishes a universal symmetry conservation law for exact-return catalysis.

\begin{theorem}[Residual symmetry preservation]
\label{thm:int-mode}
Let $G$ be a compact Lie group with identity component $G^\circ$, acting via continuous finite-dimensional unitary representations $U_S,U_C$ on $S$ and $C$, and let $\Phi$ be any $G$-covariant quantum channel (CPTP map) on $SC$, i.e., $\Phi\circ\Ad_{U_S(g)\otimes U_C(g)}=\Ad_{U_S(g)\otimes U_C(g)}\circ\Phi$. If $\omega_{SC}=\Phi(\rho\otimes c)$ satisfies exact catalyst marginal return $\omega_C=c$, then
\begin{equation}
\Stab_G(\rho)\cap G^\circ \;\subseteq\; \Stab_G(\omega_S)\cap G^\circ,
\label{eq:stab-pres}
\end{equation}
where $\Stab_G(X)=\{g\in G:U_S(g)X U_S(g)^\dagger=X\}$. Moreover, if the dimension and representation of the finite catalyst may be chosen freely, $G$-covariant and $G^\circ$-covariant channels have identical reachable system states under exact catalyst marginal return (with catalyst dimension overhead at most a factor $[G:G^\circ]$). For time translations $U_S(t)=e^{-itH_S}$ on arbitrary $(H_S,H_C)$, applying Eq.~\eqref{eq:stab-pres} to the compact connected closure torus $G_{SC}=\overline{\{(e^{-itH_S},e^{-itH_C}):t\in\RR\}}$ ($G_{SC}^\circ=G_{SC}$) enforces
\begin{equation}
C(\omega_S)\subseteq C(\rho),
\label{eq:int-mode}
\end{equation}
which persists in the trace-norm closure of achievable outputs under exact catalyst return.
\end{theorem}

\textit{Mechanism of symmetry locking.}---The proof holds for inputs of arbitrary rank (complete derivations in the Supplemental Material, SM Sec.~S1~\cite{SM}). Fixing a common Kraus representation of $\Phi$ and a spectral decomposition of $\rho$, define for each $g\in G$ the induced catalyst channel $T_g(x)=\Tr_S[\Phi(U_S(g)\rho U_S(g)^\dagger\otimes x)]=\sum_\nu K_\nu(g)xK_\nu(g)^\dagger$, so $T_e(c)=c$ at $g=e$. Let $R$ be the span of the supports of all stationary states of $T_e$, and let $\{P_j\}$ be the minimal central orthogonal projectors of the fixed-point algebra $\Fix[(T_e|_R)^\dagger]$ splitting $R=\bigoplus_j R_j$ [Fig.~\ref{fig:overview}(a)]. Two structural properties then lock the symmetry:
(i)~on any stationary catalyst state $c'$, the system output $\Tr_C\Phi(\rho\otimes c')$ depends \emph{solely} on the central sector weights $\Tr(c'P_j)$;
(ii)~the common Kraus construction yields the exact cross-identity $\sum_\nu K_\nu(e)^\dagger K_\nu(g)=\Tr[\rho U_S(g)]I_C$, producing a linear equation for $P_j U_C(g)P_k$ ($j\neq k$) that reduces at $g=e$ (where $\Tr[\rho U_S(e)]=1$) to $(I-(T_e|_R)^\dagger)(P_j Y P_k)=0$. Every fixed observable commutes with each minimal central projector $P_j$, so no nonzero fixed observable lies in an off-diagonal block $P_j\BB(\HH_C)P_k$; hence $I-(T_e|_R)^\dagger$ is invertible on $P_j\BB(\HH_C)P_k$, and the $g$-dependent linear coefficient map remains invertible in a neighborhood of $e$, forcing $P_j U_C(g)P_k=0$ near $e$. Real-analyticity along one-parameter subgroups extends this no-mixing law across the entire identity component---including transformations that do not stabilize $\rho$:
\begin{equation}
P_j U_C(g)P_k = 0 \qquad (j\neq k,\;\; g\in G^\circ).
\label{eq:no-tunnel}
\end{equation}
Now let $g\in\Stab_G(\rho)\cap G^\circ$. Because $U_S(g)\rho U_S(g)^\dagger=\rho$, joint covariance implies that $T_e$ commutes with $\Ad_{U_C(g)}$, so $U_C(g)$ maps stationary states bijectively onto stationary states and hence $U_C(g)R=R$ (preventing leakage into $R^\perp$). Combined with Eq.~\eqref{eq:no-tunnel}, this forces $U_C(g)R_j=R_j$ for every $j$. Therefore the rotated stationary state $c_g=U_C(g)cU_C(g)^\dagger$ (which outputs $U_S(g)\omega_S U_S(g)^\dagger$) has the exact same sector weights $\Tr(c_g P_j)=\Tr(c P_j)$, forcing $U_S(g)\omega_S U_S(g)^\dagger=\omega_S$.

Symmetries \emph{outside} $G^\circ$ are disconnected from the identity and can hop between sectors: lifting any $G^\circ$-covariant catalytic protocol via the induced representation on a $[G:G^\circ]$-level coset register produces a strictly $G$-covariant catalytic protocol (SM Prop.~S1~\cite{SM}; cf.\ finite-quotient reference frames in Ref.~\cite{vanLuijk2023}); for $G=\ZZ_2$, a two-level catalyst suffices. For time translations $U_S(t)=e^{-itH_S}$, commensurate spectra with $C(\rho)=\omega_0\ZZ$ ($\omega_0>0$) test the single finite time $t_*=2\pi/\omega_0$, while general incommensurate spectra follow from Smith normal form and Kronecker approximation on $G_{SC}$ (SM Sec.~S1~\cite{SM}). Physically, every period of the source remains a period of the output: an exact catalyst can amplify existing harmonics, yet can never generate new subharmonics or lengthen a source's period.

This obstruction produces macroscopic trace-distance errors. As an explicit qutrit example on $H_S=\mathrm{diag}(0,1,2)$ at $\beta=\ln 2$ ($\gamma_S=\mathrm{diag}(4,2,1)/7$), take $\rho=\ketbra{\psi}{\psi}$ with $\ket{\psi}=(\ket{0}+\ket{2})/\sqrt{2}$ ($C(\rho)=2\ZZ$) and full-rank target $\sigma=\gamma_S+\frac{1}{32}(\ketbra{0}{1}+\ketbra{1}{0})$ ($C(\sigma)=\ZZ$, $\beta[F_\beta(\rho)-F_\beta(\sigma)]\approx 1.2504$). Although rational spans coincide, Theorem~\ref{thm:int-mode} forces $(\omega_S)_{01}=0$, yielding $\Dtr(\omega_S,\sigma)\ge 1/32$, attained identically by swapping $S$ with an identical Gibbs bath copy ($\omega_S=\gamma_S$). More generally, on \emph{any} $d$-dimensional Hamiltonian $H_S$ with $m\ge 3$ distinct energies (allowing degeneracies) shifted so $e_{\min}=0, e_{\max}=E_{\max}>0$, pick one unit eigenvector $\ket{e}$ per distinct energy, set $q=m-1$, $p=1-1/(2q)$, $\ket{v}=\sqrt{1-p}\ket{e_{\min}}+\sqrt{p}\ket{e_{\max}}$, and $\ket{u}=q^{-1/2}\sum_{e<e_{\max}}\ket{e}$. For \emph{every} $\beta\in(0,\infty)$ and $\eta\in(0,1)$, the full-rank isospectral pair $\rho=(1-\eta)\ketbra{v}{v}+\frac{\eta}{d}I$ ($C(\rho)=E_{\max}\ZZ$) and $\sigma=(1-\eta)\ketbra{u}{u}+\frac{\eta}{d}I$ obeys $F_\beta(\rho)>F_\beta(\sigma)$ strictly, yet its exact optimal correlated-catalytic trace-distance error (using Theorem~\ref{thm:master-cc} below) equals
\[
e_*(\rho,\sigma) = (1-\eta)\Bigl(1-\frac{1}{m-1}\Bigr) \longrightarrow 1\quad (m\to\infty,\;\eta\downarrow 0)
\]
(SM Sec.~S1.4~\cite{SM}).

\textit{Complete finite-bath laws in three regimes.}---Combining Theorem~\ref{thm:int-mode} with a direct finite-bath multi-copy construction and equal-free-energy analysis yields complete necessary and sufficient conversion laws across three regimes [Fig.~\ref{fig:overview}(b)].

\begin{theorem}[Complete correlated-catalytic laws]
\label{thm:master-cc}
For any finite-dimensional system $(H_S,\beta)$ ($\beta\in(0,\infty)$) with $m$ distinct energy eigenvalues and any states $\rho,\sigma$ under finite-bath $\TO$ with exact catalyst marginal return:
\begin{enumerate}
    \item \textbf{Arbitrary precision (arbitrary rank):} $\rho\to\sigma$ is achievable to arbitrary precision iff $F_\beta(\rho)\ge F_\beta(\sigma)$ and $C(\sigma)\subseteq C(\rho)$.
    \item \textbf{Exact conversion to full-rank targets ($\sigma>0$):} $\rho\to\sigma$ is exactly achievable iff either $[F_\beta(\rho)>F_\beta(\sigma)\text{ and }C(\sigma)\subseteq C(\rho)]$, or there exists a unitary $W$ with $[W,H_S]=0$ and $W\rho W^\dagger=\sigma$.
    \item \textbf{Exact conversion at equal free energy ($F_\beta(\rho)=F_\beta(\sigma)$, arbitrary rank):} $\rho\to\sigma$ is exactly achievable iff there exists a unitary $W$ with $[W,H_S]=0$ and $W\rho W^\dagger=\sigma$, equivalently iff all closed-path block traces match for lengths $1\le k\le 2d^2-m$:
    \begin{equation}
    \Tr(\rho_{i_1 i_2}\rho_{i_2 i_3}\cdots\rho_{i_k i_1})=\Tr(\sigma_{i_1 i_2}\sigma_{i_2 i_3}\cdots\sigma_{i_k i_1}),
    \label{eq:closed-path}
    \end{equation}
    for all $(i_1,\dots,i_k)\in\{1,\dots,m\}^k$, where $\rho_{ij}=\Pi_i\rho\Pi_j$.
\end{enumerate}
\end{theorem}

Parts (2) and (3) rest on two mechanisms (SM Sec.~S2~\cite{SM}). For~(2), given any admissible target, a finite-bath multi-copy $\TO$ approximates its average single-site marginal to arbitrary accuracy by pairing a coordinate-balanced classical ensemble with a reference lattice of sublinear width and completing the compressed rotation within each energy shell (SM Lemma~S2; complete-shell truncation also approximates normalized discrete Gibbs-bath $\TO$ in diamond norm, SM Lemma~S3). From each $n$-copy output $\widetilde\Xi$, a standard cyclic-shift catalyst~\cite{LipkaBartosik2024,ShiraishiSagawa2021,TakagiShiraishi2022} $c_j=\frac{1}{n}\sum_{k=1}^n \rho^{\otimes(k-1)}\otimes\widetilde\Xi_{[n-k]}\otimes\ketbra{k}{k}$ ($\widetilde\Xi_{[r]}=\Tr_{r+1,\dots,n}\widetilde\Xi$) applies the $n$-copy operation on the last flag branch $k=n$, followed by a uniform right shift and cyclic flag update, restoring $\omega_{C_j}=c_j$ identically (SM Lemma~S4). Mode inclusion places $\sigma$ in the $C(\rho)$-compatible affine space, and full rank together with strict free-energy decrease allow us to surround $\sigma$ by a small simplex of admissible targets in this space; Theorem~\ref{thm:int-mode} keeps all approximating branch outputs $\omega_S^{(j)}$ in the same affine space, so sufficiently accurate approximations retain positive barycentric weights $p_j>0$ for $\sigma$, implemented exactly by a \emph{direct-sum catalyst} $c=\bigoplus_j p_j c_j$ [Fig.~\ref{fig:overview}(b)]. Moreover, the single-site decoupling bound in SM Lemma~S4 makes the residual correlation $\Dtr(\omega_{SC},\sigma\otimes c)<\delta$ arbitrarily small. For part~(1), admixing an arbitrarily small Gibbs component makes any admissible target full rank with strictly lower free energy, except in the trivial Gibbs-to-Gibbs case; note that the exact reachable set need not be closed and the existential catalyst and bath dimensions can be very large.

For~(3), let $\Psi_{SCB}=U(\rho\otimes c\otimes\gamma_B)U^\dagger$ be the global output with bath marginal $\Psi_B=\Tr_{SC}(\Psi_{SCB})$ and total Hamiltonian $H_{\mathrm{tot}}=H_S+H_C+H_B$. Exact relative-entropy conservation decomposes dissipation into bath disequilibrium plus global correlations:
\begin{align}
\beta\bigl[F_\beta(\rho)-F_\beta(\sigma)\bigr] &= D(\Psi_B\|\gamma_B) \nonumber\\
&\quad + D(\Psi_{SCB}\|\sigma\otimes c\otimes\Psi_B).
\label{eq:chain-rigidity}
\end{align}
At $F_\beta(\rho)=F_\beta(\sigma)$, both nonnegative terms vanish, forcing complete global factorization $\Psi_{SCB}=\sigma\otimes c\otimes\gamma_B$. Because $U$ commutes with $H_{\mathrm{tot}}$, the multi-time correlator $\Tr\{\prod_{j=1}^k[(\rho\otimes c\otimes\gamma_B)e^{it_j H_{\mathrm{tot}}}]\}$ equals the same trace with $\sigma$ replacing $\rho$. Both sides factorize across $S,C,B$; canceling the nonzero catalyst and bath factors near $t_j=0$ equates all closed-path block traces~\eqref{eq:closed-path}, which implies $\sigma=W\rho W^\dagger$ for an energy-conserving unitary $[W,H_S]=0$ (SM Prop.~S5~\cite{SM}; cf.\ Refs.~\cite{Futorny2017,vanLuijk2023}).

Physically, for nondegenerate $H_S$ ($m=d$) with scalar matrix elements $x_{ij}=\bra{i}\rho\ket{j}$, $y_{ij}=\bra{i}\sigma\ket{j}$, Eq.~\eqref{eq:closed-path} reduces to matching populations $x_{ii}=y_{ii}$, coherence magnitudes $|x_{ij}|=|y_{ij}|$, and energy-gauge-invariant \emph{Bargmann loop phases}~\cite{Oszmaniec2024} $\prod_{(i,j)\in\mathcal{C}}(y_{ij}/x_{ij})=1$ around the $M-d+\kappa$ fundamental cycles $\mathcal{C}$ of the coherence graph relative to any spanning forest ($M$ nonzero edges, $\kappa$ components). Consider the full-rank transpose pair $\rho,\rho^{\mathsf T}$ on $H_S=\mathrm{diag}(0,\omega,2\omega)$ ($\omega>0$) with $x_{ii}=1/3$, $x_{01}=x_{12}=\tau$, $x_{02}=-i\tau$ ($0<\tau<1/6$). Both states are mutually approachable to arbitrary precision by Theorem~\ref{thm:master-cc}(1), so \emph{every} continuous monotone under exact correlated catalysis agrees on both; by transpose symmetry, every R\'enyi free energy and time-reversal-symmetric monotone also agrees. Moreover, for equal priors, the optimal success probability among energy-invariant measurements is exactly $1/2$ on 1 or 2 copies and $1/2+(6+2\sqrt{3})\tau^3$ on 3 copies. With a common loop orientation $0\to 1\to 2\to 0$, transposition reverses $B(\rho)=x_{01}x_{12}x_{20}=+i\tau^3$ to $B(\rho^{\mathsf T})=-i\tau^3$: exact catalysis fails in both directions by Theorem~\ref{thm:master-cc}(3), while the 3-copy clockless observable $Y=(O_{012}-O_{012}^\dagger)/(2i)$ with $O_{012}=\ketbra{120}{012}$ separates them via expectations $+\tau^3$ versus $-\tau^3$ [Fig.~\ref{fig:overview}(c), SM Sec.~S2.3~\cite{SM}].

\textit{Beyond the bulk: support-stabilizer obstruction.}---Having characterized the full-rank bulk ($\sigma>0$) and the equal-free-energy boundary ($F_\beta(\rho)=F_\beta(\sigma)$), what obstructs exact conversion on the rank-deficient boundary ($\rank\sigma<d$, $F_\beta(\rho)>F_\beta(\sigma)$)? Let $P_\rho,P_\sigma$ denote the support projectors of $\rho,\sigma$. Replacing $\rho$ by $\tilde\rho=P_\rho/\rank\rho$ yields a catalyst channel related to $T_e$ by two-sided operator bounds, transferring invariant subspaces between the two channels; faithfulness of $c$ on $\supp(c)$ then produces a stationary state $c_0$ on the exact support of $c$ whose system output shares the support projector $P_\sigma$. Applying Theorem~\ref{thm:int-mode} gives an independent conservation law valid for any $G$-covariant quantum channel with exact catalyst marginal return---including both finite-bath $\TO$ and covariant Gibbs-preserving maps (SM Prop.~S6~\cite{SM}):
\begin{equation}
\Stab_{G^\circ}(P_\rho) \;\subseteq\; \Stab_{G^\circ}(P_\sigma).
\label{eq:supp-stab}
\end{equation}
The obstruction persists even when the target support \emph{strictly contains} the source support ($P_\rho\preceq P_\sigma$). On $H_S=\omega\,\mathrm{diag}(0,1,2,3)$ ($\omega>0$) with $\ket{\pm_{ij}}=(\ket{i}\pm\ket{j})/\sqrt{2}$, taking the rank-2 source $\rho$ of SM Example~S7 with support projector $P_\rho=\ketbra{+_{02}}{+_{02}}+\ketbra{+_{13}}{+_{13}}$ and the rank-3 target $\sigma_\star=(P_\rho+\ketbra{u}{u})/3$ with $\ket{u}=(\ket{0}+\ket{1}-\ket{2}-\ket{3})/2$, both states generate $\omega\ZZ$ and $F_\beta(\rho)>F_\beta(\sigma_\star)$ at every $\beta\in(0,\infty)$, with $P_\rho\preceq P_{\sigma_\star}$, strict rank increase ($2\to 3$), and diagonal support weights rising from $1/2$ to $3/4$ on every energy level. Yet $U_S(\pi/\omega)=\mathrm{diag}(1,-1,1,-1)$ fixes $P_\rho$ while mapping $\ket{u}$ into the orthogonal complement of $\supp(\sigma_\star)$, failing to preserve $\supp(\sigma_\star)$ and forbidding exact conversion under any finite-dimensional time-translation-covariant catalytic channel (SM Example~S7~\cite{SM}).

\begin{figure}[t]
\centering
\begin{tikzpicture}
\begin{axis}[
    width=0.96\columnwidth,
    height=4.35cm,
    xlabel={$m$ (distinct energy levels)},
    ylabel={Trace-distance error},
    xmin=2, xmax=12,
    ymin=0, ymax=1.05,
    xtick={2,4,6,8,10,12},
    ytick={0,0.25,0.5,0.75,1.0},
    label style={font=\scriptsize},
    tick label style={font=\scriptsize},
    grid=major,
    grid style={dashed, gray!25},
    legend style={font=\tiny, at={(0.025,0.055)}, anchor=south west, draw=black!25, fill=white, fill opacity=0.93, inner sep=1.2pt, row sep=-1pt},
]
\addplot[thick, blue!75!black, mark=*, mark size=1.4pt, domain=2:12, samples=11] {1 - 1/x};
\addlegendentry{Limit $\eta\downarrow 0$}
\addplot[thick, orange!85!black, densely dashed, domain=2:12, samples=11] {1 - 1/x - 0.01*(1 - 1/x) - sqrt(0.02 - 0.0001)};
\addlegendentry{Eq.~\eqref{eq:axis2-sep} bound}
\addplot[very thick, teal!70!black, mark=*, mark size=1.5pt, domain=2:12, samples=11] {0};
\addlegendentry{Correlated}
\end{axis}

\begin{axis}[
    at={(3.74cm,0.59cm)},
    anchor=south west,
    width=4.10cm,
    height=2.60cm,
    xmode=log,
    ymode=log,
    axis background/.style={fill=white, fill opacity=0.97},
    xlabel={$d_C$},
    ylabel={$\epsilon_{\mathrm{corr}}$ bound},
    xlabel style={font=\tiny, yshift=5pt},
    ylabel style={font=\tiny, yshift=-2pt},
    xmin=2, xmax=20,
    ymin=1.5e-6, ymax=1.2e-3,
    xtick={2,5,10,20},
    xticklabels={$2$,$5$,$10$,$20$},
    ytick={1e-5,1e-4,1e-3},
    tick label style={font=\tiny},
    grid=major,
    grid style={dotted, gray!30},
    legend style={font=\tiny, at={(0.97,0.96)}, anchor=north east, draw=black!20, fill=white, fill opacity=0.94, inner sep=1pt, row sep=-1.5pt},
    legend image post style={scale=0.55},
]
\addplot[thick, teal!75!black, domain=2:20, samples=30] {0.00749097/(4*x^2 - 1)};
\addlegendentry{$m\!\rightarrow\!\infty$}
\addplot[thick, blue!75!black, densely dashed, domain=2:20, samples=30] {0.00561823/(4*x^2 - 1)};
\addlegendentry{$m\!=\!4$}
\addplot[thick, purple!75!black, dotted, domain=2:20, samples=30] {0.00374549/(4*x^2 - 1)};
\addlegendentry{$m\!=\!2$}
\end{axis}
\end{tikzpicture}
\caption{Breakdown of full-rank convertibility without correlations (Theorem~\ref{thm:axis2}). Main panel: limiting optimal product-return error $1-1/m$ as $\eta\downarrow 0$ (blue) and analytical lower bound Eq.~\eqref{eq:axis2-sep} at $\eta=10^{-2}$ (dashed), shown for equally spaced spectra $H_S=\Delta\,\mathrm{diag}(0,\dots,m-1)$ with $d=m$ and $\beta\Delta=1$ (where $F_\beta(\rho_\eta)>F_\beta(\sigma_\eta)$ at every plotted $m$, so exact correlated catalysis attains actual error $0$, green). Inset: log--log plot of the first dimension-dependent bound in Eq.~\eqref{eq:corr-cost} at $\eta=10^{-2}$ for $m=2,4$ and its formal limit as $m\to\infty$ at fixed $d_C$. These are conditional lower bounds for exact-marginal protocols; the formal limiting curve does not represent a feasible sequence at fixed catalyst dimension.}
\label{fig:corr-gap}
\end{figure}
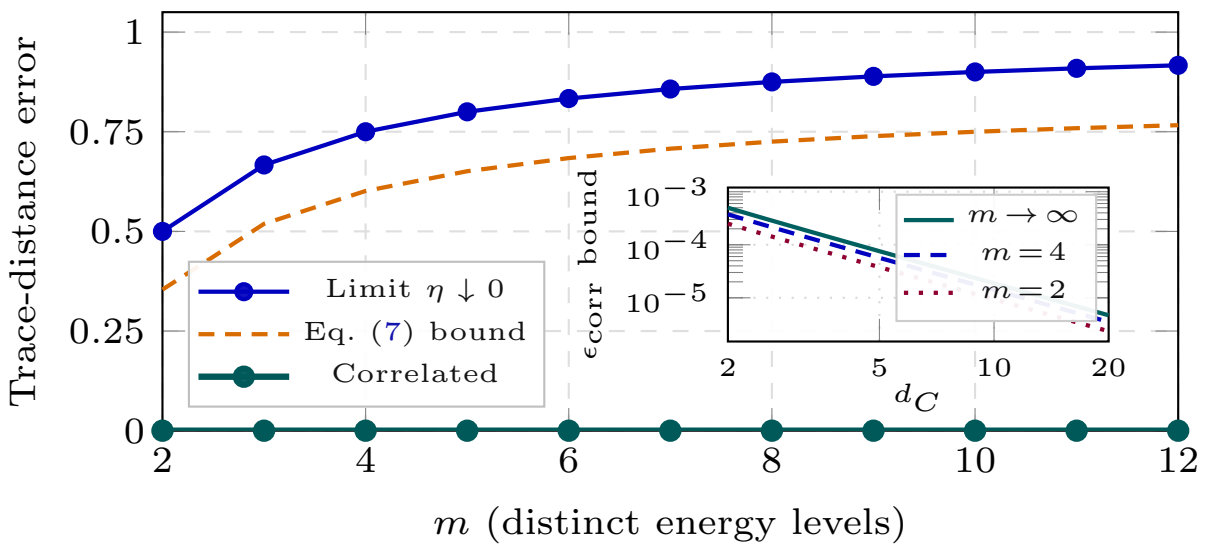

\textit{Indispensability of correlations and exact return.}---For full-rank targets at strictly lower free energy, Theorem~\ref{thm:master-cc}(2) reduces exact correlated catalysis to Bohr-mode inclusion alone. Requiring a product output can shrink the reachable set, whereas allowing error in the catalyst marginal can enlarge it.

For any $d$-dimensional $H_S$ with $m\ge 2$ distinct energies, pick one unit eigenvector $\ket{e}$ per distinct energy, set $\ket{+}=m^{-1/2}\sum_e\ket{e}$, $P=\ketbra{+}{+}$, and define for $\eta\in(0,1/4)$ the full-rank family $\rho_\eta=(1-\eta-\eta^2)\ketbra{e_{\max}}{e_{\max}}+\eta P+\frac{\eta^2}{d}I$ and $\sigma_\eta=(1-\eta)P+\frac{\eta}{d}I$ (which generates the full Bohr-mode group of $H_S$). Forbidding correlations incurs a macroscopic error obeying $\lim_{m\to\infty}\lim_{\eta\downarrow 0}\inf\Dtr(\sigma',\sigma_\eta)=1$, while correlated catalysis obeys quadratic lower bounds on residual correlation (cf.\ Ref.~\cite{RubboliTomamichel2022}):

\begin{theorem}[Uncorrelated gap and quadratic correlation cost]
\label{thm:axis2}
For any $d$-dimensional Hamiltonian $H_S$ with $m\ge 2$ distinct energies ($\omega:=e_{\max}-e_{\min}>0$) and any $\beta\in(0,\infty)$:
(1)~there exists $\eta_0(H_S,\beta)>0$ such that for all $0<\eta<\eta_0$ and every $\delta>0$, $\rho_\eta\to\sigma_\eta$ is achieved with exact marginals ($\omega_S=\sigma_\eta$, $\omega_C=c$) and residual correlation $\Dtr(\omega_{SC},\sigma_\eta\otimes c)<\delta$;
while for every $\eta\in(0,1/4)$,
(2)~every finite-dimensional product-return catalytic protocol ($\omega_{SC}=\sigma'\otimes c$) obeys
\begin{equation}
\Dtr(\sigma',\sigma_\eta)\ge \Bigl[1-\frac{1}{m}-\eta\Bigl(1-\frac{1}{d}\Bigr)-\sqrt{2\eta-\eta^2}\Bigr]_+,
\label{eq:axis2-sep}
\end{equation}
with exact limit $\lim_{\eta\downarrow 0}\inf_{\omega_{SC}=\sigma'\otimes c}\Dtr(\sigma',\sigma_\eta)=1-1/m$, attained by a fixed finite-bath catalyst-free $\TO$;
(3)~every exact correlated-catalytic protocol ($\omega_S=\sigma_\eta$, $\omega_C=c$) with catalyst dimension $d_C$ and energy bandwidth $\Lambda=\max\spec(H_C)-\min\spec(H_C)\ge 0$ incurs residual correlation $\epsilon_{\mathrm{corr}}=\Dtr(\omega_{SC},\sigma_\eta\otimes c)$ obeying
\begin{align}
\epsilon_{\mathrm{corr}} &\ge \frac{g_\eta^2}{8(4d_C^2-1)}\frac{m-1}{m} \ge \frac{g_\eta^2}{64\,d_C^2}, \nonumber\\
\epsilon_{\mathrm{corr}} &\ge \frac{g_\eta^2\cos^2(1/2)(1-\cos 1)}{8}\,\frac{\operatorname{Var}_+(H_S)}{\max\{\omega,\Lambda\}^2},
\label{eq:corr-cost}
\end{align}
where $g_\eta=\bigl(\frac{(1-\eta)^2}{2}-\eta\bigr)\bigl(1-\frac{(1-\eta)^2}{2}\bigr)>0$ and $\operatorname{Var}_+(H_S)=\frac{1}{2m^2}\sum_{i,j}(e_i-e_j)^2\ge\frac{\omega^2}{2m}$ (scaling as $\Theta(\omega^2)$ for equally spaced spectra), so $\epsilon_{\mathrm{corr}}=\Omega((\omega/\Lambda)^2)$ as $\Lambda\to\infty$.
\end{theorem}

Thus, for every member of this family with $F_\beta(\rho_\eta)>F_\beta(\sigma_\eta)$, the infimum of residual correlation over finite exact-marginal protocols is zero, yet no finite protocol attains it. The proof (SM Sec.~S3~\cite{SM}) uses two mechanisms. For~(2), multiplicativity and channel monotonicity of quantum affinity $A(X,Y)=\Tr(\sqrt{X}\sqrt{Y})$ let analyticity of $t\mapsto A(c,c_t)$ cancel the catalyst factor for arbitrary rank ($X_t=e^{-itH}Xe^{itH}$ for each subsystem's Hamiltonian $H$), yielding $\Dtr(\sigma',\sigma'_t)\le\sqrt{2\eta-\eta^2}$ and Eq.~\eqref{eq:axis2-sep} via time averaging; a fixed bath of $m-1$ thermal qubits attains the $\eta\downarrow 0$ limit $1-1/m$ without a catalyst. For~(3), sequentially reusing the same catalyst across $n$ fresh copies of $\rho_\eta$ accumulates joint error at most $n\epsilon_{\mathrm{corr}}$; for $x=1-|\langle +|+_t\rangle|^2>0$, choosing $n=\lceil 1/x\rceil$ makes the difference of the two root-fidelity powers at least $g_\eta$, yielding $\epsilon_{\mathrm{corr}}\ge \frac{g_\eta^2}{16}x|\Tr(ce^{-itH_C})|^2$. Retaining all ordered pairs of distinct energy levels in $x$ (counting repeated gaps with multiplicity) and applying termwise long-time averaging or evaluating at $t_*=1/\max\{\omega,\Lambda\}$ then gives Eq.~\eqref{eq:corr-cost} for arbitrary (even incommensurate) catalyst spectra, requiring $d_C$ and $\Lambda/\omega$ to scale at least as $\epsilon_{\mathrm{corr}}^{-1/2}$ (Fig.~\ref{fig:corr-gap}).

Allowing \emph{catalyst-return error} ($\delta_C:=\Dtr(\omega_C,c)>0$) instead enlarges the reachable set; unbounded catalyst resources allow arbitrary conversion as $\delta_C\downarrow 0$. Specifically, an energy-conserving $N$-slot cyclic SWAP on $N$ copies of $H_S$ plus a zero-energy pointer ($d_C=Nd^N$, $\Lambda=N\Delta_S$, where $\Delta_S$ is the energy spread of $H_S$, no bath) prepares \emph{any} $\sigma$ from \emph{any} $\rho$ as $\sigma\otimes c'_N$ with $\delta_C\le 1/N$ (thermodynamic embezzling~\cite{vanDamHayden2003,Ng2015,LipkaBartosik2024,Gunhan2026}). Conversely, for bounded $(d_C,\Lambda)$ ($d_C\ge 2$), entropy continuity (Audenaert--Fannes) bounds $F_\beta(\omega_S)-F_\beta(\rho)\le \Lambda\delta_C+\beta^{-1}[h(\tilde\delta_C)+\tilde\delta_C\ln(d_C-1)]$ (with $h(x)=-x\ln x-(1-x)\ln(1-x)$ and $\tilde\delta_C=\min(\delta_C,1-1/d_C)$), while factorized realization ($\omega_{SC}=\sigma_\eta\otimes\omega_C$) of the Theorem~\ref{thm:axis2} family obeys the same quadratic lower bounds Eq.~\eqref{eq:corr-cost} on $\delta_C$. Remarkably, at \emph{fixed catalyst dimension} $d_C$---even without bounding $\Lambda$---finiteness of equal-frequency partitions and compactness imply that the trace norm of every forbidden Bohr block $\|\Pi_a\omega_S\Pi_b\|_1$ ($E_a-E_b\notin C(\rho)$) vanishes uniformly over all time-translation-covariant protocols $(H_C,c,\Phi)$ as $\delta_C\downarrow 0$ (SM Sec.~S4~\cite{SM}).

\textit{Discussion.}---We have established a general symmetry conservation law for exact-return catalysis: any finite covariant catalyst preserves every residual symmetry in the identity component $G^\circ$ of a compact Lie group, with $G^\circ$ marking a sharp boundary against $G\setminus G^\circ$. In quantum thermodynamics, this resolves the open integer Bohr-mode conjecture~\cite{ShiraishiTakagi2024} with optimal trace-distance errors $(1-\eta)(1-\frac{1}{m-1})$ on every spectrum with $m\ge 3$ distinct energies (approaching $1$ as $m\to\infty$ and $\eta\downarrow 0$), yields direct finite-bath necessary and sufficient laws across arbitrary-precision, full-rank exact, and equal-free-energy regimes, and identifies clockless three-copy Bargmann loop phases as exact equal-free-energy invariants. Beyond exact return, our results connect directly to finite-size catalysis~\cite{LipkaBartosik2025}, sequential memory~\cite{LiLipkaBartosik2026}, and finite-sized clocks~\cite{Woods2019}. Open challenges include completing exact characterizations on rank-deficient boundaries beyond Eq.~\eqref{eq:supp-stab}, finding explicit quantitative rates for forbidden-block suppression at fixed $d_C$ as $\delta_C\downarrow 0$, establishing non-Abelian sufficiency, and extending these kinematic laws to finite-time local dynamics.

\textit{Acknowledgments.}---This work is supported by the National Natural Science Foundation of China under Grant No.~12275155, the Shandong Provincial Young Scientists Fund under Grant No.~ZR2025QB16, and the Youth Student Fundamental Research Funds of Shandong University under Grant No.~SDUQM2516.

\end{document}


\maketitle

\section{Complete Proof of Theorem 1 (Compact Lie Group Residual Symmetries, Induced Representations, Integer Bohr Modes, and Optimal Errors)}
\label{sec:S1}

Let $G$ be a compact Lie group with identity component $G^\circ$, acting via finite-dimensional continuous unitary representations $U_S:G\to U(\HH_S)$ and $U_C:G\to U(\HH_C)$. Let $\Phi(X)=\sum_\mu F_\mu X F_\mu^\dagger$ ($\sum_\mu F_\mu^\dagger F_\mu=I_{SC}$) be a $G$-covariant CPTP map on $\BB(\HH_S\otimes\HH_C)$:
\[
\Phi\bigl(\Ad_{U_S(g)\otimes U_C(g)}(X)\bigr) = \Ad_{U_S(g)\otimes U_C(g)}\bigl(\Phi(X)\bigr)\qquad (\forall g\in G),
\]
such that $\omega_{SC}=\Phi(\rho\otimes c)$ satisfies exact catalyst marginal return $\omega_C=\Tr_S(\omega_{SC})=c$, and set $\omega_S=\Tr_C(\omega_{SC})$.

\subsection{Kraus cross-identity, commutant structure, and central readout}

For $g\in G$, set $\rho_g:=U_S(g)\rho U_S(g)^\dagger$, $\mathcal{N}_g(x):=\Phi(\rho_g\otimes x)$, and $T_g(x):=\Tr_S[\mathcal{N}_g(x)]$. Joint covariance implies
\begin{equation}
T_g = \Ad_{U_C(g)}\circ T_e\circ \Ad_{U_C(g)^\dagger} \qquad (\forall g\in G).
\label{eq:S-cov}
\end{equation}
Fix a common Kraus representation $\Phi(X)=\sum_\mu F_\mu X F_\mu^\dagger$, a spectral decomposition $\rho=\sum_a \lambda_a\ketbra{\phi_a}{\phi_a}$ ($\lambda_a>0$), and an orthonormal basis $\{\ket{b}\}$ of $\HH_S$. Then $T_g(x)=\sum_{\nu} K_\nu(g)\,x\,K_\nu(g)^\dagger$ with multi-index $\nu=(\mu,a,b)$ and Kraus operators $K_{\mu,a,b}(g):=\sqrt{\lambda_a}(\bra{b}\otimes I_C)F_\mu(U_S(g)\ket{\phi_a}\otimes I_C)$. Summing directly over $b$, $\mu$, and $a$ yields the exact Kraus cross-identity
\begin{equation}
\sum_\nu K_\nu(e)^\dagger K_\nu(g)
= \sum_a \lambda_a (\bra{\phi_a}\otimes I_C)\Bigl(\sum_\mu F_\mu^\dagger F_\mu\Bigr)\bigl(U_S(g)\ket{\phi_a}\otimes I_C\bigr)
= \Tr\bigl(\rho U_S(g)\bigr)\,I_C =: \alpha(g)\,I_C,
\label{eq:S-kraus-cross}
\end{equation}
with $\alpha(e)=1$, valid for arbitrary $\rank\rho$ and $\supp\rho$.

Let $R:=\operatorname{span}\{\supp\tau : T_e(\tau)=\tau\}\subseteq\HH_C$ be the maximal stationary support of $T_e$, with orthogonal projector $P_R$. Taking the uniform average $\tau_*$ of finitely many stationary states whose supports span $R$ gives $T_e(\tau_*)=\tau_*$ with $\tau_*|_R>0$. From $0=\Tr[(I-P_R)T_e(\tau_*)]=\sum_\nu \Tr[(I-P_R)K_\nu(e)\tau_* K_\nu(e)^\dagger]$ we obtain $K_\nu(e)(R)\subseteq R$, i.e., $K_\nu(e)P_R=P_R K_\nu(e)P_R$. Restricting to $R$, write $K_\nu:=K_\nu(e)|_R$ ($\sum_\nu K_\nu^\dagger K_\nu=I_R$), let $(T_e|_R)^\dagger(X):=P_R T_e^\dagger(X)P_R=\sum_\nu K_\nu^\dagger X K_\nu$ be the adjoint of $T_e|_R$ on $\BB(R)$, and set $\mathcal{A}:=\Fix((T_e|_R)^\dagger)=\{A\in\BB(R):(T_e|_R)^\dagger(A)=A\}$.

\emph{Commutant structure.}---For any $A\in\mathcal{A}$ (so $A^\dagger\in\mathcal{A}$ because $(T_e|_R)^\dagger$ is Hermiticity-preserving), expanding the nonnegative Hilbert--Schmidt norm sum $\sum_\nu \|[K_\nu,A]\tau_*^{1/2}\|_2^2$ gives
\[
\sum_\nu \Tr\bigl[\tau_*(A^\dagger K_\nu^\dagger - K_\nu^\dagger A^\dagger)(K_\nu A - A K_\nu)\bigr]
= (1-1-1+1)\Tr(\tau_* A^\dagger A) = 0,
\]
using $\sum_\nu K_\nu^\dagger K_\nu=I_R$, $(T_e|_R)^\dagger(A)=A$, $(T_e|_R)^\dagger(A^\dagger)=A^\dagger$, and $T_e(\tau_*)=\tau_*$. Since $\tau_*|_R>0$ is invertible, $[K_\nu,A]=0$ for all $\nu$; repeating the identity for $A^\dagger$ gives $[K_\nu^\dagger,A]=0$. Conversely, any operator commuting with all $K_\nu$ is fixed by $(T_e|_R)^\dagger$. Hence $\mathcal{A}=\{K_\nu,K_\nu^\dagger\}'$ is a unital $*$-subalgebra of $\BB(R)$.

\emph{Central projections.}---Since the center $Z(\mathcal{A}):=\mathcal{A}\cap\mathcal{A}'$ is a commuting $*$-subalgebra of $\BB(R)$, it is spanned by a commuting finite family of Hermitian operators $\{H^{(1)},\dots,H^{(s)}\}$. Simultaneous unitary diagonalization splits $R=\bigoplus_{j=1}^r R_j$ into their joint eigenspaces with minimal central orthogonal projectors $\{P_j\}_{j=1}^r$ ($\sum_j P_j=P_R$). By multivariate Lagrange interpolation in $(H^{(1)},\dots,H^{(s)})$, each $P_j\in Z(\mathcal{A})$ and $Z(\mathcal{A})=\operatorname{span}_{\CC}\{P_1,\dots,P_r\}$. In particular, $P_j\in\mathcal{A}=\{K_\nu,K_\nu^\dagger\}'$ implies $[K_\nu,P_j]=0$ on $R$ (so $K_\nu(e)(R_j)\subseteq R_j$), and $P_j\in\mathcal{A}'$ gives $P_j A P_k=A P_j P_k=0$ for all $j\neq k$ and $A\in\mathcal{A}$.

\emph{Central readout.}---For any system observable $O\in\BB(\HH_S)$,
\[
M := \mathcal{N}_e^\dagger(O\otimes I_C) = \sum_{\mu,a,b,b'}\bra{b'}O\ket{b}\,K_{\mu,a,b'}(e)^\dagger K_{\mu,a,b}(e).
\]
Because $K_\nu(e)P_R=P_R K_\nu(e)P_R$ and $P_R K_{\nu'}(e)^\dagger=P_R K_{\nu'}(e)^\dagger P_R$, we have $P_R K_{\nu'}(e)^\dagger K_\nu(e) P_R = K_{\nu'}^\dagger K_\nu$, so $M|_R:=P_R M P_R\in\mathcal{A}'$, and the adjoint $L:=(T_e|_R)^\dagger$ maps $\mathcal{A}'$ into itself. Equip $\BB(R)$ with the weighted inner product $\langle X,Y\rangle_{\tau_*}:=\Tr(\tau_* X^\dagger Y)$ and norm $\|X\|_{\tau_*}=\sqrt{\langle X,X\rangle_{\tau_*}}$. Expanding $\sum_\nu \|(X K_\nu - K_\nu L(X))\tau_*^{1/2}\|_2^2\ge 0$ yields the contraction identity
\[
\|X\|_{\tau_*}^2 - \|L(X)\|_{\tau_*}^2 = \sum_\nu \bigl\|(X K_\nu - K_\nu L(X))\tau_*^{1/2}\bigr\|_2^2 \ge 0 \implies \|L(X)\|_{\tau_*}\le \|X\|_{\tau_*}.
\]
If $z\in\ker((I-L)|_{\mathcal{A}'})\cap\mathrm{im}((I-L)|_{\mathcal{A}'})$ satisfies $Lz=z$ and $z=y-Ly$, then $L^n y = y - nz$, so $n\|z\|_{\tau_*}=\|y-L^n y\|_{\tau_*}\le 2\|y\|_{\tau_*}$ for all $n\ge 1$, forcing $z=0$. By rank--nullity on finite-dimensional $\mathcal{A}'$,
\[
\mathcal{A}' = \ker\bigl((I-L)|_{\mathcal{A}'}\bigr)\oplus\mathrm{im}\bigl((I-L)|_{\mathcal{A}'}\bigr) = Z(\mathcal{A})\oplus(I-L)(\mathcal{A}').
\]
Writing $M|_R = \sum_{j=1}^r a_j P_j + (Y - (T_e|_R)^\dagger(Y))$ with $Y\in\mathcal{A}'$, every stationary state $c'$ of $T_e$ ($\supp c'\subseteq R$) obeys $\Tr[c'(Y-(T_e|_R)^\dagger(Y))]=0$, yielding the exact central readout identity
\begin{equation}
\Tr\bigl[\Phi(\rho\otimes c')(O\otimes I_C)\bigr] = \Tr(c' M|_R) = \sum_{j=1}^r a_j \Tr(c' P_j).
\label{eq:S-readout}
\end{equation}

\subsection{Block orthogonality and symmetry preservation}

Since $K_\nu(e)(R_j)\subseteq R_j$, we have $K_\nu(e)P_j=P_j K_\nu(e)P_j$ and $P_j K_\nu(e)^\dagger=P_j K_\nu(e)^\dagger P_j$ on $\HH_C$. Moreover, $[K_\nu,P_k]=0$ implies $T_e(P_k\tau_* P_k)=P_k\tau_* P_k$, and Eq.~\eqref{eq:S-cov} gives $T_g(U_C(g)P_k\tau_* P_k U_C(g)^\dagger)=U_C(g)P_k\tau_* P_k U_C(g)^\dagger$, so $K_\nu(g)(U_C(g)R_k)\subseteq U_C(g)R_k$. Writing $\widetilde K_\nu(g):=U_C(g)^\dagger K_\nu(g)U_C(g)$, this reads $K_\nu(g)U_C(g)P_k = U_C(g)P_k\widetilde K_\nu(g)P_k$. Multiplying Eq.~\eqref{eq:S-kraus-cross} on the left by $P_j$ and on the right by $U_C(g)P_k$ gives, for $X(g):=P_j U_C(g)P_k$ ($j\neq k$),
\begin{equation}
\alpha(g)\,X(g) = \sum_\nu P_j K_\nu(e)^\dagger X(g)\widetilde K_\nu(g)P_k =: \mathcal{L}_{jk}(g)\bigl(X(g)\bigr).
\label{eq:S-cross}
\end{equation}
At $g=e$, $\alpha(e)=1$ and $\mathcal{L}_{jk}(e)(Y)=(T_e|_R)^\dagger(Y)$ on $P_j\BB(\HH_C)P_k$; any fixed point $Y=P_j Y P_k\in\mathcal{A}$ vanishes since $P_j P_k=0$. Thus $I-\mathcal{L}_{jk}(e)$ is invertible on $P_j\BB(\HH_C)P_k$, so by continuity of $g\mapsto \alpha(g)I-\mathcal{L}_{jk}(g)$, there is an open neighborhood $W\subseteq G^\circ$ of $e$ on which $X(g)=0$. Since $G^\circ$ is a compact connected Lie group, the exponential map is surjective onto $G^\circ$, so every $g\in G^\circ$ lies on a one-parameter subgroup $t\mapsto\exp(t\xi)$ along which $t\mapsto P_j U_C(\exp(t\xi))P_k$ is an entire power series vanishing near $t=0$, hence identically zero. (Independently of compactness, any continuous finite-dimensional representation of a Lie group is real-analytic on the connected manifold $G^\circ$, yielding the same vanishing.) Therefore
\begin{equation}
P_j U_C(g)P_k = 0 \qquad (\forall g\in G^\circ,\ \forall j\neq k).
\label{eq:S-block-orth}
\end{equation}

Now take any $g\in\Stab_G(\rho)\cap G^\circ$. Since $\rho_g=\rho$, Eq.~\eqref{eq:S-cov} shows that $T_e$ commutes with $\Ad_{U_C(g)}$, so $\Ad_{U_C(g)}$ and $\Ad_{U_C(g)^{-1}}$ map stationary states of $T_e$ bijectively onto stationary states, forcing $U_C(g)R=R$ (no leakage into $R^\perp$). Combined with Eq.~\eqref{eq:S-block-orth}, this forces $U_C(g)R_j=R_j$ and $[U_C(g),P_j]=0$ on $R$ for every $j$. Consequently, the stationary state $c_g:=U_C(g)cU_C(g)^\dagger$ (which has system output $\Ad_{U_S(g)}(\omega_S)$) obeys $\Tr(c_g P_j)=\Tr(c P_j)$ for all $j$, and Eq.~\eqref{eq:S-readout} yields $\Tr[\Ad_{U_S(g)}(\omega_S)O]=\Tr(\omega_S O)$ for all $O\in\BB(\HH_S)$, proving $\Stab_G(\rho)\cap G^\circ\subseteq\Stab_G(\omega_S)\cap G^\circ$.

\subsection{Disconnected compact groups and integer Bohr modes}

\begin{proposition}[Equivalence of $G$ and $G^\circ$ under unrestricted finite catalysts]
\label{prop:S-induced}
Let $G$ be a compact Lie group with identity component $G^\circ$ and finite index $n_G:=[G:G^\circ]<\infty$. When the finite-dimensional catalyst representation and dimension are unrestricted, the exact correlated-catalytic reachable sets under $G^\circ$-covariant channels and under $G$-covariant channels coincide, with catalyst dimension overhead a factor of at most $n_G$.
\end{proposition}

\begin{proof}
Every $G$-covariant channel is $G^\circ$-covariant. Conversely, suppose a $G^\circ$-covariant channel $\Phi_0$ on $\HH_S\otimes\HH_C$ achieves $\Phi_0(\rho\otimes c)=\omega_{SC}$ with $\omega_C=c$. Fix coset representatives $h_1=e,h_2,\dots,h_{n_G}$ so $G=\bigsqcup_{i=1}^{n_G} h_i G^\circ$, and define the permutation $\pi_g\in S_{n_G}$ and cocycle $k(g,i)\in G^\circ$ uniquely by $gh_i=h_{\pi_g(i)}k(g,i)$. On $\widetilde\HH_C:=\HH_C\otimes\CC^{n_G}$, define the induced unitary representation $\widetilde U_C(g)(\ket{\psi}\otimes\ket{i}):=(U_C(k(g,i))\ket{\psi})\otimes\ket{\pi_g(i)}$, catalyst state $\widetilde c:=c\otimes\ketbra{1}{1}$, and pinched channel $\widetilde\Phi$ on $\BB(\HH_S\otimes\HH_C\otimes\CC^{n_G})$ annihilating off-diagonal $i\neq j$ blocks and mapping diagonal blocks as
\[
\widetilde\Phi\bigl(X_{ii}\otimes\ketbra{i}{i}\bigr) := \Bigl(\Ad_{U_S(h_i)\otimes I_C}\circ\Phi_0\circ\Ad_{U_S(h_i)^\dagger\otimes I_C}(X_{ii})\Bigr)\otimes\ketbra{i}{i}.
\]
Because $h_{\pi_g(i)}^{-1}g = k(g,i)h_i^{-1}$ with $k(g,i)\in G^\circ$, $G^\circ$-covariance of $\Phi_0$ yields strict $G$-covariance on every diagonal block, while both $\widetilde\Phi\circ\Ad_{U_S(g)\otimes\widetilde U_C(g)}$ and $\Ad_{U_S(g)\otimes\widetilde U_C(g)}\circ\widetilde\Phi$ annihilate every off-diagonal block; by linearity, $\widetilde\Phi$ is strictly $G$-covariant. Since $h_1=e$, $\widetilde\Phi(\rho\otimes\widetilde c)=\Phi_0(\rho\otimes c)\otimes\ketbra{1}{1}$ returns $\widetilde c$ identically with system marginal $\omega_S$.
\end{proof}

\begin{remark}[Sharpness of $G^\circ$ via a $\ZZ_2$ counterexample]
Take $G=\ZZ_2=\{e,g\}$ ($G^\circ=\{e\}$, $n_G=2$) acting on a qubit $S$ by $U_S(g)=\sigma_z$. The $G^\circ$-covariant replacement channel $\Phi_0(X)=\Tr(X)\ketbra{+}{+}$ ($\dim\HH_C=1$) maps the $\ZZ_2$-invariant state $\rho=\ketbra{0}{0}$ to $\omega_S=\ketbra{+}{+}$. Proposition~\ref{prop:S-induced} lifts this to a strictly $\ZZ_2$-covariant exact correlated-catalytic protocol with $\dim\widetilde\HH_C=2$ ($\widetilde U_C(g)=\sigma_x$, $\widetilde c=\ketbra{0}{0}$), breaking the discrete ambient $\ZZ_2$ symmetry while returning $\widetilde c$ identically.
\end{remark}

\emph{Time translations and integer Bohr modes.}---For $U_S(t)=e^{-itH_S}$ and $U_C(t)=e^{-itH_C}$, pass to the compact connected closure torus $G_{SC}:=\overline{\{(e^{-itH_S},e^{-itH_C}):t\in\RR\}}$ in $U(\HH_S)\times U(\HH_C)$, where $G_{SC}^\circ=G_{SC}$ and $\Phi$ remains $G_{SC}$-covariant by continuity. Let $\Omega_\rho:=\{E_a-E_b:\Pi_a\rho\Pi_b\neq 0\}$ and $C(\rho):=\operatorname{span}_{\ZZ}(\Omega_\rho)$.
\begin{enumerate}
    \item \emph{Commensurate spectra ($E_a-E_b=n_{ab}\Delta$, $n_{ab}\in\ZZ$):} If $\Omega_\rho\subseteq\{0\}$ then $C(\rho)=\{0\}$, so $\rho$ is invariant for all $t\in\RR$ and hence so is $\omega_S$. Otherwise set $d_{\mathrm{gcd}}:=\gcd\{|n_{ab}|:E_a-E_b\in\Omega_\rho\setminus\{0\}\}\ge 1$, giving $C(\rho)=\omega_0\ZZ$ with $\omega_0:=d_{\mathrm{gcd}}\Delta>0$. At $t_*:=2\pi/\omega_0$, $(e^{-it_* H_S},e^{-it_* H_C})\in\Stab_{G_{SC}}(\rho)$ forces $\Ad_{e^{-it_* H_S}}(\omega_S)=\omega_S$ by Sec.~\ref{sec:S1}.2, whence $d_{\mathrm{gcd}}\mid n$ for every $n\Delta\in\Omega_{\omega_S}$, i.e., $C(\omega_S)\subseteq C(\rho)$.
    \item \emph{General incommensurate spectra:} If $H_S\propto I_S$ ($m=1$), then $\Gamma:=\operatorname{span}_{\ZZ}\{E_a-E_b\}=\{0\}$ and the claim is trivial; assume $q:=\rank\Gamma\ge 1$ and choose a $\ZZ$-basis $\{\nu_1,\dots,\nu_q\}$ of $\Gamma\cong\ZZ^q$ (which are automatically $\QQ$-linearly independent), identifying each $\gamma\in\Gamma$ with its coordinate vector $\mathbf{v}(\gamma)\in\ZZ^q$. Let $A$ be the $q\times N$ integer matrix with columns $\{\mathbf{v}(\gamma):\gamma\in\Omega_\rho\}$, and reduce it to Smith normal form $UAV=\mathrm{diag}(d_1,\dots,d_k,0,\dots,0)$ ($U\in GL_q(\ZZ)$, $V\in GL_N(\ZZ)$, $d_j\in\ZZ_{>0}$). If some $\omega\in\Omega_{\omega_S}\setminus C(\rho)$, then $\mathbf{y}:=U\mathbf{v}(\omega)$ violates either $y_{j_0}=0$ ($j_0>k$) or $d_{j_0}\mid y_{j_0}$ ($j_0\le k$). Setting $\phi_{j_0}=\pi/y_{j_0}$ ($j_0>k$) or $2\pi/d_{j_0}$ ($j_0\le k$), $\phi_j=0$ ($j\neq j_0$), and $\boldsymbol{\theta}:=U^{\mathsf T}\boldsymbol{\phi}$ ensures $\mathbf{v}(\gamma)^{\mathsf T}\boldsymbol{\theta}\in 2\pi\ZZ$ ($\forall\gamma\in\Omega_\rho$) while $\mathbf{v}(\omega)^{\mathsf T}\boldsymbol{\theta}\notin 2\pi\ZZ$. By Kronecker's approximation theorem, a sequence $t_n\in\RR$ satisfies $t_n\nu_\alpha\to\theta_\alpha\pmod{2\pi}$ ($\forall\alpha$), so passing to a convergent subsequence gives $(u_S,u_C)=\lim_\ell(e^{-it_{n_\ell}H_S},e^{-it_{n_\ell}H_C})\in\Stab_{G_{SC}}(\rho)$ with $\Ad_{u_S}(\omega_S)\neq\omega_S$, contradicting Sec.~\ref{sec:S1}.2.
\end{enumerate}
Because $C(\omega_S)\subseteq C(\rho)$ is a finite system of linear equalities $\Pi_a\omega_S\Pi_b=0$ ($E_a-E_b\notin C(\rho)$) independent of $(C,H_C,c,B)$, it persists in the trace-norm closure of achievable system outputs under exact catalyst marginal return.

\subsection{Pure-input qutrit witness (\texorpdfstring{$1/32$}{1/32}) and universal full-rank optimal error \texorpdfstring{$e_*=(1-\eta)(1-\frac{1}{m-1})$}{e*=(1-eta)(1-1/(m-1))}}

\emph{Qutrit witness ($1/32$).}---For $H_S=\mathrm{diag}(0,1,2)$, $\beta=\ln 2$, $\gamma_S=\mathrm{diag}(4,2,1)/7$, $\rho=\ketbra{\psi}{\psi}$ with $\ket{\psi}=(\ket{0}+\ket{2})/\sqrt{2}$ ($C(\rho)=2\ZZ$, rational span $C'(\rho):=\operatorname{span}_{\QQ}\Omega_\rho=\QQ$), and $\sigma=\gamma_S+\frac{1}{32}(\ketbra{0}{1}+\ketbra{1}{0})>0$ ($D(\rho\|\gamma_S)=\ln(7/2)\approx 1.2528$, $D(\sigma\|\gamma_S)\approx 2.371\times 10^{-3}$, $\beta[F_\beta(\rho)-F_\beta(\sigma)]\approx 1.2504$), Theorem~1 forces $(\omega_S)_{01}=0$. Testing against $A=\ketbra{0}{1}+\ketbra{1}{0}$ ($\|A\|_\infty=1$) gives $\Dtr(\omega_S,\sigma)\ge\frac{1}{2}|\Tr[A(\sigma-\omega_S)]|=1/32$, attained identically by swapping $S$ with an identical Gibbs bath copy ($\omega_S=\gamma_S$).

\emph{Universal optimal error on any Hamiltonian with $m\ge 3$ distinct energies.}---Partition the energy eigenbasis into $k$ equivalence classes under $E_a-E_b\in C(\rho)$ with orthogonal projectors $Q_\alpha$, and define the Gibbs-preserving pinching map $\mathcal{P}(X):=\sum_{\alpha=1}^k Q_\alpha X Q_\alpha$. Define the optimal trace-distance error under exact correlated catalysis as $e_*(\rho,\sigma):=\inf_{\omega_S\text{ achievable}}\Dtr(\omega_S,\sigma)$. By Theorem~2(1) below, this infimum reduces to a minimum over the closed feasible set:
\[
e_*(\rho,\sigma) = \min\bigl\{\Dtr(\sigma,\tau) : \tau\ge 0,\ \Tr\tau=1,\ \mathcal{P}(\tau)=\tau,\ D(\tau\|\gamma_S)\le D(\rho\|\gamma_S)\bigr\}.
\]
Whenever $F_\beta(\sigma)\le F_\beta(\rho)$, $\mathcal{P}(\sigma)$ is feasible, and writing $\mathcal{P}$ as a uniform average of $k$ phase unitaries (one being $I$) yields $e_*\le \Dtr(\sigma,\mathcal{P}(\sigma))\le (1-d\lambda_{\min}(\sigma))(1-1/k)$.

To saturate this bound on \emph{any} $d$-dimensional Hamiltonian $H_S$ with $m\ge 3$ distinct energies (allowing degeneracies), shift $H_S$ so $e_{\min}=0$ and $e_{\max}=:E_{\max}>0$, pick one unit eigenvector $\ket{e}$ per distinct energy $e$, set $q:=m-1\ge 2$ and $p:=1-\frac{1}{2q}$, and define for any $\eta\in(0,1)$:
\[
\ket{v}=\sqrt{1-p}\ket{e_{\min}}+\sqrt{p}\ket{e_{\max}},\qquad
\ket{u}=q^{-1/2}\sum_{e<e_{\max}}\ket{e},
\]
\[
\rho=(1-\eta)\ketbra{v}{v}+\frac{\eta}{d}I,\qquad
\sigma=(1-\eta)\ketbra{u}{u}+\frac{\eta}{d}I.
\]
Both $\rho,\sigma>0$ are full-rank and isospectral ($S(\rho)=S(\sigma)$). For every $\beta\in(0,\infty)$ and $\eta\in(0,1)$, $\langle H_S\rangle_v=pE_{\max} > \frac{q-1}{q}E_{\max}\ge \langle H_S\rangle_u$ (since $e_{\min}=0$ and every $e<e_{\max}$ obeys $e<E_{\max}$), so $F_\beta(\rho)>F_\beta(\sigma)$ strictly. Moreover, $C(\rho)=E_{\max}\ZZ$ merges only $e_{\min}$ and $e_{\max}$, leaving the remaining $q-1$ levels isolated ($k=q=m-1$). Let $Q:=\sum_{e<e_{\max}}\ketbra{e}{e}$. Any allowed output $\omega_S$ with $C(\omega_S)\subseteq C(\rho)$ is diagonal on the compressed block $Q\omega_S Q$ spanned by $\{\ket{e}:e<e_{\max}\}$, so $\Tr[A\omega_S]=0$ for $A:=\ketbra{u}{u}-Q/q$; since $0\preceq A+I/q\preceq I$ is a valid POVM effect, $\Dtr(\omega_S,\sigma)\ge \Tr[(A+I/q)(\sigma-\omega_S)]=\Tr(A\sigma)=(1-\eta)(1-1/q)$. Conversely, $\mathcal{P}(\sigma)=(1-\eta)Q/q+\frac{\eta}{d}I>0$ satisfies $C(\mathcal{P}(\sigma))=\{0\}\subseteq C(\rho)$ and $F_\beta(\mathcal{P}(\sigma))\le F_\beta(\sigma)<F_\beta(\rho)$, so Theorem~2(2) achieves $\mathcal{P}(\sigma)$ exactly with $\Dtr(\mathcal{P}(\sigma),\sigma)=(1-\eta)(1-1/q)$, establishing $e_*(\rho,\sigma)=(1-\eta)(1-\frac{1}{m-1})$ identically (which approaches $1$ as $m\to\infty$ and $\eta\downarrow 0$). (For commensurate spectra, $C'(\rho)=C'(\sigma)$ also coincide.)

\section{Self-Contained Proof of Theorem 2 (Finite-Bath Multi-Copy Construction, Direct-Sum Exactification, and Equal-Free-Energy Rigidity)}
\label{sec:S2}

\subsection{Self-contained finite-bath multi-copy average-marginal construction}

We establish a fully self-contained finite-bath multi-copy $\TO$ lemma requiring no infinite heat baths (cf.\ the semi-infinite reference-ladder construction in Ref.~\cite{ShiraishiTakagi2025}; we also record Lemma~\ref{lem:bath-trunc} for approximating thermal operations with a normalized discrete Gibbs bath arbitrarily well in diamond norm).

\begin{lemma}[Self-contained finite-bath multi-copy average-marginal $\TO$]
\label{lem:finite-bath-multicopy}
Let $\rho,\tau$ be states on $(S,H_S,\beta)$ ($\beta\in(0,\infty)$) satisfying $F_\beta(\rho)>F_\beta(\tau)$ and $C(\tau)\subseteq C(\rho)$. For every $\varepsilon>0$, there exist $N_{\mathrm{tot}}\ge 1$ and a finite-bath $\TO$ $\Lambda$ on $S^{\otimes N_{\mathrm{tot}}}$ (implemented by an energy-conserving unitary on $S^{\otimes N_{\mathrm{tot}}}\otimes B$ with a finite Gibbs bath $\gamma_B$) whose output $\Xi:=\Lambda(\rho^{\otimes N_{\mathrm{tot}}})$ obeys both
\begin{equation}
\Dtr\!\left(\frac{1}{N_{\mathrm{tot}}}\sum_{i=1}^{N_{\mathrm{tot}}}\Xi_i,\;\tau\right) < \varepsilon
\qquad\text{and}\qquad
\bar b := \frac{1}{N_{\mathrm{tot}}}\sum_{i=1}^{N_{\mathrm{tot}}}\Dtr(\Xi,\tau_i\otimes\Xi_{\bar i}) < \varepsilon,
\label{eq:S-multicopy}
\end{equation}
where $\Xi_i$ is the reduced state on the $i$-th copy of $S$, $\Xi_{\bar i}:=\Tr_i\Xi$, and $\tau_i$ places $\tau$ on slot $i$.
\end{lemma}

\begin{proof}
Write $R_\rho:=D(\rho\|\gamma_S)>R_\tau:=D(\tau\|\gamma_S)$ and $\Gamma:=C(\rho)$. Let $\{\nu_1,\dots,\nu_r\}$ be a $\ZZ$-basis of $\Gamma\cong\ZZ^r$. (If $r=0$, then $[\tau,H_S]=0$, so $\tau$ diagonalizes within each energy shell; taking a single-point reference box with $k=0$, Step~3 prepares the eigenvalue distribution and a local energy-conserving unitary rotates each shell back to the eigenbasis of $\tau$, yielding $\Dtr(\Xi,\tau^{\otimes n})\le\varepsilon_{\mathrm{cl}}$ and hence $b_i\le 2\varepsilon_{\mathrm{cl}}$ for Eq.~\eqref{eq:S-decouple}. Assume $r\ge 1$ below.)

\emph{Step 1 (Coordinate-balanced classical target).}---Partition the energy eigenbasis of $H_S$ into equivalence classes under $E_a-E_b\in\Gamma$, writing $E_a=b_\alpha+\boldsymbol{\nu}\cdot\mathbf{x}_a$ ($\mathbf{x}_a\in\ZZ^r$) inside class $\alpha$. Since $C(\tau)\subseteq\Gamma$, $\tau$ is block-diagonal across classes and diagonalizes within classes as $\tau=V\mathrm{diag}(\lambda_j)V^\dagger$. Within each class, the matrix $(|V_{aj}|^2)$ is doubly stochastic; taking a Birkhoff decomposition across classes gives class-preserving permutations $\pi$ with probabilities $p_\pi>0$ ($\sum_\pi p_\pi=1$) such that $|V_{aj}|^2=\sum_\pi p_\pi\mathbf{1}_{\{a=\pi(j)\}}$. Introduce a finite classical flag $F$ with energies $-\beta^{-1}\ln p_\pi$ (so $Z_F=\sum_\pi p_\pi=1$ and $\gamma_F=\sum_\pi p_\pi\ketbra{\pi}{\pi}$) and the classical state
\[
\xi_{SF} := \sum_{\pi,j} p_\pi \lambda_j \ketbra{\pi(j),\pi}{\pi(j),\pi}.
\]
Direct computation gives $S(\xi_{SF})=S(\tau)+H(p)$, $\langle H_S\rangle_\xi=\Tr(\tau H_S)$, and $\langle H_F\rangle_\xi=\beta^{-1}H(p)$, whence $D(\xi_{SF}\|\gamma_S\otimes\gamma_F)=D(\tau\|\gamma_S)=R_\tau$. Moreover, applying the class-preserving unitary $VP_\pi^\dagger$ ($P_\pi\ket{j}=\ket{\pi(j)}$) on branch $\pi$ maps $\ket{\pi(j)}$ to $\sum_a V_{aj}\ket{a}$; averaging jointly over $(\pi,j,a)$ with weights $p_\pi\lambda_j|V_{aj}|^2$ gives zero mean coordinate shift: $\mathbb{E}[\mathbf{x}_{\pi(j)}-\mathbf{x}_a]=\sum_{\pi,j}p_\pi\lambda_j\mathbf{x}_{\pi(j)}-\sum_{a,j}\lambda_j|V_{aj}|^2\mathbf{x}_a=\mathbf{0}$.

\emph{Step 2 (Paying all auxiliary costs from the free-energy surplus).}---Let $P_b$ be the classical distribution on the $d^b$ basis states obtained after total-energy dephasing of $\rho^{\otimes b}$ (realizable by a finite zero-energy Gibbs switch over phase unitaries) and diagonalization within each energy shell. The dephasing has at most $(b+1)^m$ distinct projectors, so $D(P_b\|\gamma_S^{\otimes b})\ge bR_\rho - m\ln(b+1)$ by the pinching inequality. Fix $b$ large enough that $b^{-1}D(P_b\|\gamma_S^{\otimes b})>R_\tau$, and take $n\in b\mathbb{N}$ large while reserving $k$ additional copies of $\rho$ (so $N_{\mathrm{tot}}=n+k$). Fix reference box sizes $L\ge 1$ and $N:=\lceil n^{2/3}\rceil>L$. Define the large reference lattice $\{-N,\dots,N\}^r$ with energies $\boldsymbol{\nu}\cdot\mathbf{z}$ and target state $\ket{0}_N$, whose Gibbs relative-entropy cost is $\ln Z_N\le r\ln(2N+1)+\beta N\sum_{\ell=1}^r|\nu_\ell|=o(n)$. The small reference box $\{-L,\dots,L\}^r$ and the finite isometric-dilation ancilla of Step~4 initialized in pure energy eigenstates carry $O(1)$ relative-entropy cost for fixed $(L,k)$. All auxiliary registers enter in their Gibbs states, and the classical target $Q_0$ is the product of $\xi_{SF}^{\otimes n}$ with these pure auxiliary eigenstates.

\emph{Step 3 (Finite-bath classical transition).}---On the joint classical space of $J$ microstates with Gibbs distribution $g$ and block-i.i.d.\ input $P=P_b^{\otimes(n/b)}\otimes g_{\mathrm{aux}}$, pick $R_\tau<B<A<b^{-1}D(P_b\|\gamma_S^{\otimes b})$. By the law of large numbers, $P(T)\to 1$ for $T:=\{\ln(P/g)\ge nA\}$ with $u:=g(T)\le e^{-nA}$. Truncating $Q_0$ to $\{\ln(Q_0/g)\le nB\}$ (with retained mass $v\to 1$ since auxiliary log-likelihoods are $o(n)$) and renormalizing gives $Q$ with $D_{\mathrm{TV}}(Q,Q_0)\to 0$ and $uQ_i/g_i\le e^{-n(A-B)}/v\le 1$ entrywise for all large $n$. Hence the column-stochastic matrix $G$ outputting $Q$ on columns in $T$ and $(g-uQ)/(1-u)$ otherwise is entrywise nonnegative, obeys $Gg=g$, and satisfies $D_{\mathrm{TV}}(GP,Q_0)\le P(T^c)+D_{\mathrm{TV}}(Q,Q_0)\to 0$. For fixed $n$, write composite energies as $E_i=E_0+\boldsymbol{\mu}\cdot\mathbf{a}_i$ ($\boldsymbol{\mu}$ a $\ZZ$-basis of the gap group, $\mathbf{a}_i\in\ZZ^s$) and take a finite bath on $\mathbf{z}\in[-M,M]^s\cap\ZZ^s$ with energies $\boldsymbol{\mu}\cdot\mathbf{z}$ and degeneracies $d_{\mathbf{z}}:=\lceil K e^{\beta\boldsymbol{\mu}\cdot\mathbf{z}}\rceil$. Let $a_M:=\min_{\mathbf{z}\in[-M,M]^s}e^{\beta\boldsymbol{\mu}\cdot\mathbf{z}}>0$. On every interior total-energy shell $\mathbf{w}$ (where all $\mathbf{w}-\mathbf{a}_i\in[-M,M]^s$), allocate $N_{ij}:=\lfloor G_{ij} K e^{\beta\boldsymbol{\mu}\cdot(\mathbf{w}-\mathbf{a}_j)}\rfloor$ microstate transitions from $j$ to $i$; column sums are $\le d_{\mathbf{w}-\mathbf{a}_j}$, row sums are $\le d_{\mathbf{w}-\mathbf{a}_i}$ by $Gg=g$, and the per-row/column deficits (each at most $J+1$) match in total and are completed arbitrarily into a shell permutation (acting as identity on boundary shells), inducing an actual stochastic matrix $\widehat G$. Because the unnormalized Gibbs weights $d_{\mathbf{z}}e^{-\beta\boldsymbol{\mu}\cdot\mathbf{z}}\in[K,K+a_M^{-1}]$ and rounding errors scale as $O(J/(Ka_M))$, choosing $M$ large first (to bound geometric boundary weight as $O(1/M)$ once $K$ dominates $a_M^{-1}$) and then $K$ large drives $\max_j D_{\mathrm{TV}}(\widehat G_{\cdot j},G_{\cdot j})\to 0$. Setting the total classical error budget
\[
\varepsilon_{\mathrm{cl}} := P(T^c) + D_{\mathrm{TV}}(Q,Q_0) + \max_j D_{\mathrm{TV}}(\widehat G_{\cdot j},G_{\cdot j})
\]
ensures $D_{\mathrm{TV}}(\widehat G P, Q_0)\le \varepsilon_{\mathrm{cl}}$, where the first two terms vanish as $n\to\infty$ and the third vanishes for fixed $n$ by choosing $M$ and then $K$.

\emph{Step 4 (Finite phase reference from $k$ copies of $\rho$).}---Set $\ket{\eta_L}:=(2L+1)^{-r/2}\sum_{\mathbf{z}\in[-L,L]^r}\ket{\mathbf{z}}$ on the small box (energies $\boldsymbol{\nu}\cdot\mathbf{z}$). Let $K_{\mathrm{tor}}$ be the compact joint closure torus of time evolution on $S$ and the small box. Since every small-box energy gap lies in $\Gamma=C(\rho)$, every $g\in K_{\mathrm{tor}}$ fixing $\rho$ fixes $\eta_L:=\ketbra{\eta_L}{\eta_L}$, so the orbit map $\rho_g\mapsto\eta_{L,g}$ is well-defined and uniformly continuous on the compact orbit. For fixed $L$, choose a finite net of the input orbit with mesh $h_k\to 0$. Apply a fixed informationally complete POVM separately to each of the $k$ copies, linearly reconstruct $\hat\rho$ from the empirical frequencies, and prepare $\eta_{L,\hat g}$ for the nearest net point $\rho_{\hat g}$ (which obeys $\|\rho_{\hat g}-\rho_g\|_1\le 2\|\hat\rho-\rho_g\|_1+h_k$, allowing non-positive linear estimates $\hat\rho$). Finite-outcome concentration and bounded linear inversion drive the reconstruction error to zero uniformly over the orbit; uniform continuity of the orbit map gives vanishing output error $\varepsilon_{\mathrm{ref}}(k)\to 0$, and $K_{\mathrm{tor}}$-Haar twirling yields a strictly covariant channel $\mathcal{E}$ preserving this uniform bound. Decomposing the covariant Choi matrix by energy transfer gives Kraus operators $K_{\delta l}$ with $H_L K_{\delta l}-K_{\delta l}H_{S^{\otimes k}}=\delta K_{\delta l}$. Fixing a $k$-copy energy eigenstate $\ket{x_0}$ (energy $E_{x_0}$) and using the pure ancilla states $\ket{0}_L\ket{\mathrm{in}}$ paid for in Step~2, the map
\[
\ket{x}\ket{0}_L\ket{\mathrm{in}} \longmapsto \sum_{\delta,l}\ket{x_0}\bigl(K_{\delta l}\ket{x}\bigr)_L\ket{\delta,l},\qquad E_{\delta,l}:=E_{\mathrm{in}}-E_{x_0}-\delta,
\]
is an energy-conserving finite-dimensional isometry, hence extends shell by shell to a finite-dimensional energy-conserving unitary. Since $N>L$, transferring $\ket{\boldsymbol{\ell}}_L\ket{0}_N\mapsto\ket{0}_L\ket{\boldsymbol{\ell}}_N$ (strictly energy-conserving) loads the reference into the large box while retaining the $k$ original system slots (contributing fraction $k/(n+k)$ to the average marginal).

\emph{Step 5 (Single-shot finite-box polar-decomposition unitary).}---On the auxiliary space $\ell^2(\ZZ^r)$, each slot's ideal lifted rotation $\ket{\pi(j),\pi,\mathbf{z}}\mapsto \sum_a V_{aj}\ket{a,\pi,\mathbf{z}+\mathbf{x}_{\pi(j)}-\mathbf{x}_a}$ is strictly unitary and energy-conserving. Let $U_\infty$ be the product of these $n$ commuting-shift slot rotations acting across slots $1,\dots,n$. Conditional on the classical input string, distinct output strings are orthogonal; tracing out the slots and flags therefore yields a mixture of translated reference states with product weights generated by $p_\pi\lambda_j|V_{aj}|^2$. For the final box measurement on the ideal input $\zeta:=\xi_{SF}^{\otimes n}\otimes\eta_L$ ($\eta_L$ supported inside $[-L,L]^r\subset[-N,N]^r$), the total displacement thus has the law of a sum of $n$ independent bounded zero-mean vectors $\mathbf{D}_i=\mathbf{x}_{\pi_i(j_i)}-\mathbf{x}_{a_i}$ (Step~1), while the joint output can remain coherent and correlated. Letting $P_N$ project onto $[-N,N]^r$ (tensored with identity on $(SF)^{\otimes n}$), Chebyshev's inequality bounds the tail weight outside the large box by
\[
p_{\mathrm{out}} := \Tr\bigl[(I-P_N)U_\infty\zeta U_\infty^\dagger\bigr] \le \frac{n\,\mathbb{E}\|\mathbf{D}\|_2^2}{(N-L)^2} = O(n^{-1/3}) \to 0.
\]
Because $P_N$ and $U_\infty$ both commute with total energy, the finite-box compression $R:=P_N U_\infty P_N$ on $(SF)^{\otimes n}\otimes\HH_N$ is block-diagonal across total-energy shells (each block square); taking its polar decomposition $R=W|R|$ and extending the partial isometry shell by shell yields a strictly energy-conserving finite-dimensional unitary $W$ on $(SF)^{\otimes n}\otimes\HH_N$ with $W^\dagger R=|R|$. Compressing the product of all $n$ rotations in one shot avoids accumulating sequential truncation errors: since $P_N\zeta P_N=\zeta$ and $P_N W=W$,
\[
\|(U_\infty-W)\sqrt{\zeta}\|_2^2 = 2\Tr[\zeta(I-|R|)] \le 2\Tr[\zeta(I-R^\dagger R)] = 2p_{\mathrm{out}},
\]
so purifying $\zeta$ gives $\Dtr(W\zeta W^\dagger, U_\infty\zeta U_\infty^\dagger)\le\sqrt{2p_{\mathrm{out}}}$.

\emph{Step 6 (Average marginal, single-slot decoupling, and limit order).}---Under $U_\infty\zeta U_\infty^\dagger$, tracing out all remaining slots, all flags, and the reference box fixes the remaining output indices identically on bra and ket, leaving entry $(a,a')$ in the same $\Gamma$-class on slot $i\le n$ equal to $\tau_{aa'}\bra{\eta_L}T_{\mathbf{x}_{a'}-\mathbf{x}_a}\ket{\eta_L}=\tau_{aa'}\prod_{\ell=1}^r(1-u_\ell)_+$ (and $0$ across classes), where $u_\ell:=|(\mathbf{x}_{a'}-\mathbf{x}_a)_\ell|/(2L+1)$. Setting $D_x:=\max_{a\sim a'}\|\mathbf{x}_a-\mathbf{x}_{a'}\|_1$, the product obeys $1-\prod_{\ell=1}^r(1-u_\ell)_+\le\sum_{\ell=1}^r u_\ell\le D_x/(2L+1)$; since $\|\tau\|_2\le 1$ and $\|X\|_1\le\sqrt{d}\|X\|_2$, the single-slot marginal error is at most $\frac{\sqrt{d}\,D_x}{2(2L+1)}$ uniformly in $n$. Combining all errors by channel contractivity gives
\[
\Dtr\!\left(\frac{1}{n+k}\sum_{i=1}^{n+k}\Xi_i,\;\tau\right) \le \varepsilon_{\mathrm{cl}}+\varepsilon_{\mathrm{ref}}(k)+\sqrt{2p_{\mathrm{out}}}+\frac{\sqrt{d}\,D_x}{2(2L+1)}+\frac{k}{n+k}.
\]
Furthermore, define $b_i:=\Dtr(\Xi,\tau_i\otimes\Xi_{\bar i})$ for all $1\le i\le N_{\mathrm{tot}}=n+k$. For any regular slot $i\le n$, because all ideal lifted rotations act on disjoint slot-flag registers and their lattice shifts commute, we may reorder slot $i$ to act first on $\ket{\eta_L}$ in the ideal infinite-lattice comparison (where the $k$ retained reference slots hold the fixed output state $\ketbra{x_0}{x_0}$). Replacing only slot $i$'s controlled shift by the identity (while keeping $VP_\pi^\dagger$) changes each pure branch vector by at most $s_L:=\sqrt{2D_x/(2L+1)}$ (since $\|(T_{\mathbf{v}}-I)\ket{\eta_L}\|_2^2=2(1-\bra{\eta_L}T_{\mathbf{v}}\ket{\eta_L})\le 2D_x/(2L+1)$) and completely decouples slot $i$ as $\tau_i\otimes Z_{\bar i}$ upon averaging over $(\pi,j)$ and tracing out flags and the reference lattice. Adding the protocol errors gives $\Dtr(\Xi,\tau_i\otimes Z_{\bar i})\le e:=s_L+\varepsilon_{\mathrm{cl}}+\varepsilon_{\mathrm{ref}}(k)+\sqrt{2p_{\mathrm{out}}}$, whence tracing out slot $i$ and applying the triangle inequality yields $b_i\le 2e$ for $1\le i\le n$, while trivially $b_i\le 1$ for the remaining $k$ slots:
\begin{equation}
b_i \le 2e\quad (1\le i\le n), \qquad
\bar b = \frac{1}{N_{\mathrm{tot}}}\sum_{i=1}^{N_{\mathrm{tot}}} b_i \le 2e + \frac{k}{n+k}.
\label{eq:S-decouple}
\end{equation}
Choosing first $L$ large, then $k$ large, then $n\in b\mathbb{N}$ large (with $N=\lceil n^{2/3}\rceil>L$), and finally finite classical bath parameters $M$ and then $K$ makes both the average marginal error and $\bar b$ strictly less than any prescribed $\varepsilon>0$.
\end{proof}

\begin{lemma}[Complete-shell finite-bath truncation]
\label{lem:bath-trunc}
Let $\Lambda$ be a thermal operation on finite-dimensional $\HH_X$ implemented by an energy-conserving unitary $U$ with a discrete trace-class Gibbs bath $\gamma_B=\sum_b w_b\Pi_b^B$ ($w_b=e^{-\beta b}/Z_B>0$, $\sum_b w_b\rank\Pi_b^B=1$). For every $\delta\in(0,1/2)$, there exist a finite sub-bath $B_\delta\subset B$ and an energy-conserving unitary $U_\delta$ on $\HH_X\otimes\HH_{B_\delta}$ such that $\Lambda_\delta(\cdot):=\Tr_{B_\delta}[U_\delta(\cdot\otimes\gamma_{B_\delta})U_\delta^\dagger]$ obeys $\|\Lambda_\delta-\Lambda\|_\diamond\le 2\delta$ and $\Dtr(\Lambda_\delta(\xi),\Lambda(\xi))\le\delta$ for every state $\xi$.
\end{lemma}

\begin{proof}
Pick a finite level set $I_0$ with $W_0:=\sum_{b\in I_0}w_b\rank\Pi_b^B\ge 1-\delta$. If $W_0=1$, $B$ is finite and we take $B_\delta=B$; otherwise set $\mathcal{E}_0:=\{e+b:e\in\spec(H_X),b\in I_0\}$ and $I_1:=\{b'\in\spec(H_B):\exists e'\in\spec(H_X),\,e'+b'\in\mathcal{E}_0\}$ with weight $W_1\in[W_0,1]$. Define $\HH_{B_\delta}:=\bigoplus_{b\in I_1}\HH_b^B$ and let $U_\delta$ agree with $U$ on every shell $E\in\mathcal{E}_0$ and act as identity elsewhere (strictly unitary and energy-conserving). Writing $\gamma_B=W_0\gamma_0+(1-W_0)\gamma_{\mathrm{tail}}$ and $\gamma_{B_\delta}=\frac{W_0}{W_1}\gamma_0+(1-\frac{W_0}{W_1})\gamma'_{\mathrm{tail}}$ (omitting the second term if $W_1=W_0$), both channels share the CPTP branch $\Lambda_0(\cdot):=\Tr_B[U(\cdot\otimes\gamma_0)U^\dagger]$ with weight $W_0$, giving $\Lambda=W_0\Lambda_0+(1-W_0)\Lambda_{\mathrm{rem}}$ and $\Lambda_\delta=W_0\Lambda_0+(1-W_0)\Lambda'_{\mathrm{rem}}$ with valid CPTP remainders, hence $\|\Lambda_\delta-\Lambda\|_\diamond\le 2(1-W_0)\le 2\delta$ and $\Dtr(\Lambda_\delta(\xi),\Lambda(\xi))\le 1-W_0\le\delta$.
\end{proof}

\begin{lemma}[Direct-sum exactification and arbitrarily small residual correlation]
\label{lem:exactify}
Suppose $\sigma>0$, $F_\beta(\rho)>F_\beta(\sigma)$, and $C(\sigma)\subseteq C(\rho)$. Then for every $\delta>0$, there exist a finite bath, a finite direct-sum catalyst $C=\bigoplus_j C_j$, and a finite-bath $\TO$ achieving $\rho\to\sigma$ with \emph{exact} marginals ($\omega_S=\sigma$, $\omega_C=c$) and residual correlation $\Dtr(\omega_{SC},\sigma\otimes c)<\delta$.
\end{lemma}

\begin{proof}
Let $\mathcal{M}(\rho):=\{\tau=\tau^\dagger:\Tr\tau=1,\ \Pi_a\tau\Pi_b=0\ \forall\, E_a-E_b\notin C(\rho)\}$ be the mode-compatible affine subspace, with tangent space $\mathcal{V}_0=\{X=X^\dagger:\Tr X=0,\ \Pi_a X\Pi_b=0\ \forall\,E_a-E_b\notin C(\rho)\}$ of real dimension $D\le d^2-1$ (if $D=0$, $\mathcal{M}(\rho)=\{\sigma\}$ is trivial; assume $D\ge 1$). Fix a Hilbert--Schmidt orthonormal basis $\{M_1,\dots,M_D\}$ of $\mathcal{V}_0$. Let $\Delta F:=F_\beta(\rho)-F_\beta(\sigma)>0$, $L_{\mathrm{Lip}}:=\|H_S\|_\infty+\beta^{-1}\max\{|\ln(\lambda_{\min}(\sigma)/2)|,1\}$ be a trace-norm Lipschitz constant for $F_\beta$ on density matrices with $\tau\succeq\frac{1}{2}\lambda_{\min}(\sigma)I$, $r_*:=\min\{\lambda_{\min}(\sigma)/2,\,\Delta F/(4L_{\mathrm{Lip}}),\,\delta\}>0$, and $r_0:=r_*/(D\sqrt{d})>0$. Define $D+1$ vertices in $\mathcal{M}(\rho)$:
\[
\tau_j := \sigma + r_0 M_j\quad (j=1,\dots,D), \qquad \tau_{D+1} := \sigma - r_0\sum_{j=1}^D M_j.
\]
Each vertex obeys $\|\tau_j-\sigma\|_2\le r_0\sqrt{D}\le r_*/\sqrt{d}$, hence $\|\tau_j-\sigma\|_1\le r_*$, so $\tau_j\succeq\frac{1}{2}\lambda_{\min}(\sigma)I>0$, $F_\beta(\tau_j)<F_\beta(\rho)$, and $\Dtr(\tau_j,\sigma)\le\delta/2$, while $\sigma=\frac{1}{D+1}\sum_{j=1}^{D+1}\tau_j$. Set $\varepsilon_0:=\frac{r_0}{24(D+1)^2}>0$ and $\tilde\varepsilon:=\min(\varepsilon_0,\delta/2)$. For each $j=1,\dots,D+1$:
\begin{enumerate}
    \item By Lemma~\ref{lem:finite-bath-multicopy} (and Eq.~\eqref{eq:S-decouple}), choose $n_j\ge 1$ and a finite-bath $\TO$ $\widetilde\Lambda_{n_j}^{(j)}$ (with finite bath $B_j$ and energy-conserving unitary $\widetilde U_j$) whose output $\widetilde\Xi^{(j)}:=\widetilde\Lambda_{n_j}^{(j)}(\rho^{\otimes n_j})$ satisfies $\bar b_j:=\frac{1}{n_j}\sum_{i=1}^{n_j}\Dtr(\widetilde\Xi^{(j)},(\tau_j)_i\otimes\widetilde\Xi^{(j)}_{\bar i})<\tilde\varepsilon$ (which automatically implies $\Dtr(\frac{1}{n_j}\sum_i\widetilde\Xi^{(j)}_i,\tau_j)\le\bar b_j<\varepsilon_0$; Lemma~\ref{lem:bath-trunc} also applies whenever an original normalized discrete-bath output already satisfies the single-site decoupling estimate, as a global trace-distance truncation error $\alpha$ increases each $b_i$ by at most $2\alpha$).
    \item Write the prefix marginals $\widetilde\Xi^{(j)}_{[r]}:=\Tr_{r+1,\dots,n_j}\widetilde\Xi^{(j)}$ ($\widetilde\Xi^{(j)}_{[0]}:=1$) and single-slot marginals $\widetilde\Xi^{(j)}_i$. On $C_j:=S^{\otimes(n_j-1)}\otimes F_j$ ($H_{C_j}$ the sum of $n_j-1$ copy Hamiltonians plus $H_{F_j}=0$), define the standard cyclic-shift catalyst
    \[
    c_j := \frac{1}{n_j}\sum_{k=1}^{n_j} \rho^{\otimes(k-1)}\otimes \widetilde\Xi^{(j)}_{[n_j-k]}\otimes\ketbra{k}{k}_{F_j}.
    \]
    Controlled on $k=n_j$, apply $\widetilde U_j$ on the $n_j$ system-plus-catalyst slots and fresh Gibbs bath $B_j$ (acting as identity for $k<n_j$), followed by the uniform right cyclic shift $(x_1,\dots,x_{n_j})\mapsto(x_{n_j},x_1,\dots,x_{n_j-1})$ (moving slot $n_j$ into the system register $S$) and flag update $k\mapsto 1+(k\bmod n_j)$; denote this complete energy-conserving branch unitary on $SC_jB_j$ by $U_j$. On branch $1\le k<n_j$, the pre-shift state $\rho^{\otimes k}\otimes\widetilde\Xi^{(j)}_{[n_j-k]}$ shifts into system slot $r:=n_j-k$ of $\widetilde\Xi^{(j)}$ paired with catalyst marginal $\rho^{\otimes k}\otimes\widetilde\Xi^{(j)}_{[r-1]}$ at flag $k+1$; on branch $k=n_j$, $\widetilde\Xi^{(j)}$ shifts into slot $r:=n_j$ paired with $\widetilde\Xi^{(j)}_{[n_j-1]}$ at flag $1$. Hence $\omega_{C_j}^{(j)}=c_j$ holds \emph{identically}, $\omega_S^{(j)}=\frac{1}{n_j}\sum_{i=1}^{n_j}\widetilde\Xi^{(j)}_i$ obeys $\Dtr(\omega_S^{(j)},\tau_j)<\varepsilon_0$ and $\omega_S^{(j)}\in\mathcal{M}(\rho)$ automatically by Theorem~1, and by data processing on each orthogonal flag branch (tracing out slots $>r$ and tensoring independent $\rho^{\otimes(n_j-r)}$),
    \[
    \Dtr\bigl(\omega_{SC_j}^{(j)},\,\tau_j\otimes c_j\bigr)
    = \frac{1}{n_j}\sum_{r=1}^{n_j}\Dtr\bigl(\widetilde\Xi^{(j)}_{r,[1..r-1]},\,\tau_j\otimes\widetilde\Xi^{(j)}_{[r-1]}\bigr)
    \le \frac{1}{n_j}\sum_{r=1}^{n_j} b_r^{(j)} = \bar b_j < \delta/2.
    \]
\end{enumerate}

Let $x_j\in\RR^D$ be the coordinates of $\omega_S^{(j)}-\sigma$ in $\{M_1,\dots,M_D\}$ (with unperturbed $x_j^{(0)}=r_0 e_j$ for $j\le D$ and $x_{D+1}^{(0)}=-r_0\mathbf{1}$). Setting $b:=-x_{D+1}$ and $b^{(0)}:=-x_{D+1}^{(0)}$ and eliminating $p_{D+1}=1-\sum_{j=1}^D p_j$, the condition $\sum_{j=1}^{D+1}p_j x_j=0$ becomes $Ap=b$, where column $j$ of $A$ is $x_j-x_{D+1}$. Unperturbed, $A_0=r_0(I_D+\mathbf{1}\mathbf{1}^{\mathsf T})$ has inverse $A_0^{-1}=\frac{1}{r_0}(I_D-\frac{1}{D+1}\mathbf{1}\mathbf{1}^{\mathsf T})$ with $\|A_0^{-1}\|_{\infty\to\infty}=\frac{2D-1}{(D+1)r_0}<\frac{2}{r_0}$ and solution $p^{(0)}=\frac{1}{D+1}\mathbf{1}$. Since $\|x_j-x_j^{(0)}\|_\infty\le 2\Dtr(\omega_S^{(j)},\tau_j)<2\varepsilon_0$, setting $\Delta b:=b-b^{(0)}$ and $\Delta A:=A-A_0$ gives $\|\Delta b\|_\infty<2\varepsilon_0$, $\|\Delta A\|_{\infty\to\infty}<4D\varepsilon_0$, and $\|A_0^{-1}\Delta A\|_{\infty\to\infty}<\frac{8D\varepsilon_0}{r_0}=\frac{D}{3(D+1)^2}<\frac{1}{2}$. By the Neumann series $(I+A_0^{-1}\Delta A)^{-1}$, $A$ is invertible and
\[
\|p-p^{(0)}\|_\infty \le 2\|A_0^{-1}\|_{\infty\to\infty}\bigl(\|\Delta b\|_\infty + \|\Delta A\|_{\infty\to\infty}\|p^{(0)}\|_\infty\bigr) < \frac{24\varepsilon_0}{r_0} = \frac{1}{(D+1)^2},
\]
ensuring $p_j>\frac{D}{(D+1)^2}>0$ ($j\le D$) and $p_{D+1}>\frac{1}{(D+1)^2}>0$. Assembling the direct-sum catalyst $\HH_C:=\bigoplus_j\HH_{C_j}$, $H_C:=\bigoplus_j H_{C_j}$, $c:=\bigoplus_j p_j c_j$, finite tensor-product bath $B:=\bigotimes_j B_j$, and energy-conserving unitary $U:=\bigoplus_j(U_j\otimes I_{B_{\neq j}})$ realizes $\omega_S=\sum_j p_j\omega_S^{(j)}=\sigma$ and $\omega_C=\bigoplus_j p_j c_j=c$ identically, while direct-sum additivity of the trace norm gives
\[
\Dtr(\omega_{SC},\sigma\otimes c) = \sum_j p_j\Dtr\bigl(\omega_{SC_j}^{(j)},\sigma\otimes c_j\bigr) \le \sum_j p_j\bigl[\bar b_j + \Dtr(\tau_j,\sigma)\bigr] < \delta.
\]
\end{proof}

\subsection{Arbitrary-precision closure, full-rank exactness, and equal-free-energy rigidity}

\textit{Proof of Theorem 2(1).}---Necessity of $F_\beta(\rho)\ge F_\beta(\sigma)$ follows from Eq.~\eqref{eq:S-chain} below; necessity of $C(\sigma)\subseteq C(\rho)$ is Theorem~1. For sufficiency, if $F_\beta(\rho)=F_\beta(\gamma_S)$ then $\rho=\gamma_S=\sigma$; otherwise $F_\beta(\rho)>F_\beta(\gamma_S)$, and for any $\varepsilon\in(0,1)$, $\sigma_\varepsilon:=(1-\varepsilon)\sigma+\varepsilon\gamma_S>0$ satisfies $C(\sigma_\varepsilon)=C(\sigma)\subseteq C(\rho)$ and $F_\beta(\sigma_\varepsilon)\le (1-\varepsilon)F_\beta(\sigma)+\varepsilon F_\beta(\gamma_S)<F_\beta(\rho)$ by convexity of $F_\beta$, so Lemma~\ref{lem:exactify} achieves $\sigma_\varepsilon$ exactly with $\Dtr(\sigma_\varepsilon,\sigma)\le\varepsilon$.

\textit{Proof of Theorem 2(2).}---Necessity follows from Eq.~\eqref{eq:S-chain}, Theorem~1, and Theorem~2(3) when $F_\beta(\rho)=F_\beta(\sigma)$. Sufficiency follows from Lemma~\ref{lem:exactify} when $F_\beta(\rho)>F_\beta(\sigma)$ and trivially by applying $W$ when $[W,H_S]=0$ and $W\rho W^\dagger=\sigma$.

\textit{Proof of Theorem 2(3).}---Suppose $\Psi_{SCB}=U(\rho\otimes c\otimes\gamma_B)U^\dagger$ satisfies $[U,H_{\mathrm{tot}}]=0$, $\Tr_{CB}\Psi_{SCB}=\sigma$, and $\Tr_{SB}\Psi_{SCB}=c$. Unitary invariance of relative entropy and the product-reference chain rule give
\begin{align}
D(\rho\|\gamma_S)+D(c\|\gamma_C)
&= D(\Psi_{SCB}\|\gamma_S\otimes\gamma_C\otimes\gamma_B) \nonumber\\
&= D(\sigma\|\gamma_S)+D(c\|\gamma_C)+D(\Psi_B\|\gamma_B)+D(\Psi_{SCB}\|\sigma\otimes c\otimes\Psi_B),
\label{eq:S-chain}
\end{align}
so $\beta[F_\beta(\rho)-F_\beta(\sigma)]=D(\Psi_B\|\gamma_B)+D(\Psi_{SCB}\|\sigma\otimes c\otimes\Psi_B)$. At $F_\beta(\rho)=F_\beta(\sigma)$, both nonnegative terms vanish, forcing $U(\rho\otimes c\otimes\gamma_B)U^\dagger=\sigma\otimes c\otimes\gamma_B$. For any $k\ge 1$ and $t_1,\dots,t_k\in\RR$, conjugating $\prod_{j=1}^k(\rho e^{it_j H_S})\otimes\prod_{j=1}^k(c e^{it_j H_C})\otimes\prod_{j=1}^k(\gamma_B e^{it_j H_B})$ by $U$, taking traces, and canceling the continuous catalyst and bath trace factors near $t=0$ (where $\Tr(c^k)>0$ and $\Tr(\gamma_B^k)>0$) gives
\[
\Tr\bigl(\rho e^{it_1 H_S}\cdots\rho e^{it_k H_S}\bigr) = \Tr\bigl(\sigma e^{it_1 H_S}\cdots\sigma e^{it_k H_S}\bigr) \qquad \forall (t_1,\dots,t_k)\in(-\varepsilon,\varepsilon)^k.
\]
Expanding $e^{it_j H_S}=\sum_{a=1}^m e^{it_j E_a}\Pi_a$ and matching coefficients via Vandermonde linear independence equates all closed-path block traces $\Tr(\rho_{i_1 i_2}\cdots\rho_{i_k i_1})=\Tr(\sigma_{i_1 i_2}\cdots\sigma_{i_k i_1})$. Proposition~\ref{prop:S-closed-path} below then yields $W\in U(\HH_S)$ with $[W,H_S]=0$ and $W\rho W^\dagger=\sigma$ (cf.\ also connected-group unitary cancellation in Ref.~\cite{vanLuijk2023}).

\subsection{Closed-path bound (\texorpdfstring{$2d^2-m$}{2d\string^2-m}), unitary equivalence, and 3-copy readout}

\begin{proposition}[Closed-path criterion for energy-conserving unitary equivalence]
\label{prop:S-closed-path}
Let $H_S=\sum_{i=1}^m E_i\Pi_i$ ($E_1,\dots,E_m$ distinct) on $\HH_S$ ($\dim\HH_S=d$), and $\rho_{ij}:=\Pi_i\rho\Pi_j$, $\sigma_{ij}:=\Pi_i\sigma\Pi_j$ for Hermitian $\rho,\sigma\in M_d(\CC)$. There exists $W\in U(\HH_S)$ with $[W,H_S]=0$ and $W\rho W^\dagger=\sigma$ iff
\begin{equation}
\Tr(\rho_{i_1 i_2}\rho_{i_2 i_3}\cdots\rho_{i_k i_1}) = \Tr(\sigma_{i_1 i_2}\sigma_{i_2 i_3}\cdots\sigma_{i_k i_1})
\label{eq:S-closed-path}
\end{equation}
for all $(i_1,\dots,i_k)\in\{1,\dots,m\}^k$ (allowing repeated indices) and all $k\ge 1$, for which $1\le k\le 2d^2-m$ is a self-contained sufficient cutoff (for nondegenerate $H_S$, $1\le k\le d$ suffices).
\end{proposition}

\begin{proof}
Necessity is immediate since $[W,H_S]=0\iff W\Pi_i W^\dagger=\Pi_i$ ($\forall i$). For sufficiency, let $\mathcal{W}\subseteq M_d(\CC)\oplus M_d(\CC)$ be the unital $*$-subalgebra generated by $\{(\Pi_1,\Pi_1),\dots,(\Pi_m,\Pi_m),(\rho,\sigma)\}$. Filter $\mathcal{W}$ by $\rho$-degree: $\mathcal{W}_0:=\operatorname{span}_{\CC}\{(\Pi_i,\Pi_i)\}$ ($\dim\mathcal{W}_0=m$), and $\mathcal{W}_n$ is the span of paired words $(\Pi_{i_0}\rho\Pi_{i_1}\cdots\rho\Pi_{i_r},\,\Pi_{i_0}\sigma\Pi_{i_1}\cdots\sigma\Pi_{i_r})$ of degree $0\le r\le n$. If $\mathcal{W}_n=\mathcal{W}_{n-1}$, right-multiplying by $(\rho\Pi_j,\sigma\Pi_j)$ gives $\mathcal{W}_{n+1}=\mathcal{W}_n=\mathcal{W}$. Starting at $\dim\mathcal{W}_0=m$ inside dimension $2d^2$, stabilization yields $\mathcal{W}_{2d^2-m}=\mathcal{W}$. Every non-closed word ($i_0\neq i_r$) has zero trace because $\Pi_{i_r}\Pi_{i_0}=0$ by orthogonality of distinct energy projectors, so $\ell(A,B):=\Tr(A)-\Tr(B)$ vanishes on every generator of $\mathcal{W}_{2d^2-m}$ by~\eqref{eq:S-closed-path} and hence on all of $\mathcal{W}$. In particular, $\|p(\rho,\Pi)\|_2^2=\|p(\sigma,\Pi)\|_2^2$ for every noncommutative polynomial $p$, inducing a trace-preserving $*$-isomorphism $\psi:\mathcal{A}_\rho\to\mathcal{A}_\sigma$ sending $\Pi_i\mapsto\Pi_i$ and $\rho\mapsto\sigma$.

To construct $W$, split $\HH_S$ along the minimal central projections $\{z_c\}$ of $Z(\mathcal{A}_\rho)$ (Sec.~\ref{sec:S1}.1; every element of $\mathcal{A}_\rho$ commutes with each $z_c$). Since $\Tr\psi(z_c)=\Tr z_c$, each block $z_c\HH_S$ has the same dimension as $\psi(z_c)\HH_S$; summing block unitaries $W=\sum_c W_c$ reduces to $Z(\mathcal{A}_\rho)=\CC I$. Choose a maximal orthogonal family of minimal projections $e_1,\dots,e_s\in\mathcal{A}_\rho$ ($\sum_a e_a=I$); since $\rank\psi(e_a)=\Tr\psi(e_a)=\Tr(e_a)=\rank e_a$, pick a unitary isometry $V_1:e_1\HH\to\psi(e_1)\HH$. Because the Hilbert--Schmidt orthogonal complement in $\mathcal{A}_\rho$ of the nonzero two-sided $*$-ideal $\mathcal{I}:=\operatorname{span}_{\CC}(\mathcal{A}_\rho e_1\mathcal{A}_\rho)$ is a complementary two-sided $*$-ideal whose unit lies in $Z(\mathcal{A}_\rho)=\CC I$, we have $\mathcal{I}=\mathcal{A}_\rho$, so for each $a$ there exists $X_a\in\mathcal{A}_\rho$ with $Y_a:=e_a X_a e_1\neq 0$. By minimality of $e_1$, $e_1\mathcal{A}_\rho e_1=\CC e_1$, so $Y_a^\dagger Y_a=\lambda_a e_1$ ($\lambda_a>0$), and $u_a:=\lambda_a^{-1/2}Y_a\in\mathcal{A}_\rho$ ($u_1:=e_1$) satisfies $u_a^\dagger u_a=e_1$ and $u_a u_a^\dagger=e_a$. Then $W:=\sum_{a=1}^s \psi(u_a)V_1 u_a^\dagger$ obeys $W^\dagger W=I$ and $WAW^\dagger=\psi(A)$ for all $A\in\mathcal{A}_\rho$.
\end{proof}

\emph{Nondegenerate spanning-forest criterion and exact 3-copy readout.}---When $H_S$ is nondegenerate ($m=d$, $\Pi_i=\ketbra{i}{i}$), write scalar matrix elements $x_{ij}=\bra{i}\rho\ket{j}$, $y_{ij}=\bra{i}\sigma\ket{j}$. Checking $k=1,2$ equates $x_{ii}=y_{ii}$ and $|x_{ij}|=|y_{ij}|$. On nonzero coherence edges $\{i,j\}$ of the coherence graph $G_\rho$ ($M$ edges, $\kappa$ components), set $r_{ij}=y_{ij}/x_{ij}=r_{ji}^{-1}$. Choose any spanning forest $T$ of $G_\rho$; each of the $M-d+\kappa$ non-tree edges closes a unique fundamental cycle $\mathcal{C}\in\mathcal{C}_T$ of length $\le d$. Necessity of $\prod_{(i,j)\in\mathcal{C}}r_{ij}=1$ is immediate; conversely, setting $u_{\mathrm{root}}=1$ per component and propagating $u_j=u_i r_{ij}^*$ along tree edges defines $W=\mathrm{diag}(u_0,\dots,u_{d-1})$ ($[W,H_S]=0$) with $W\rho W^\dagger=\sigma$.

For arbitrary degeneracies, on $\HH_S^{\otimes k}$ with $H_S^{(k)}=\sum_{r=1}^k I^{\otimes(r-1)}\otimes H_S\otimes I^{\otimes(k-r)}$ and left cyclic shift $C_k\ket{v_1,\dots,v_k}=\ket{v_2,\dots,v_k,v_1}$, the operator $O_{\mathbf{i}}:=C_k(\Pi_{i_1}\otimes\cdots\otimes\Pi_{i_k})$ satisfies $[O_{\mathbf{i}},H_S^{(k)}]=0$ and $\Tr(O_{\mathbf{i}}\rho^{\otimes k})=\Tr(\rho_{i_1 i_2}\cdots\rho_{i_k i_1})$, so its Hermitian quadratures are energy-conserving observables measurable without an external clock. On the three-level transpose pair $H_S=\mathrm{diag}(0,\omega,2\omega)$ ($\omega>0$) with $x_{ii}=1/3$, $x_{01}=x_{12}=\tau$, $x_{02}=-i\tau$ ($0<\tau<1/6$), let $\mathcal{D}_k$ denote total-energy dephasing on $S^{\otimes k}$ and $D_{\mathrm{inv}}^{(k)}:=\frac{1}{2}\|\mathcal{D}_k(\rho^{\otimes k}-(\rho^{\mathsf T})^{\otimes k})\|_1$ be the maximum total variation distance attainable by any energy-invariant POVM. Then $\mathcal{D}_1(\rho)=\mathcal{D}_1(\rho^{\mathsf T})=I/3$, and on two copies every energy-conserving entry ($\Delta_1+\Delta_2=0$) is either a product of diagonal entries, a product of real adjacent coherences ($x_{01},x_{12}\in\RR$), or $|x_{02}|^2=\tau^2$, so $D_{\mathrm{inv}}^{(1)}=D_{\mathrm{inv}}^{(2)}=0$ identically. On three copies, nonzero entries of $\mathcal{D}_3(\rho^{\otimes 3}-(\rho^{\mathsf T})^{\otimes 3})$ require energy shifts summing to $0$ with an odd number of $0\leftrightarrow 2$ factors, i.e., permutations of $\pm(2,-1,-1)\omega$, each of magnitude $2\tau^3$. Shell $2\omega$ splits into three disjoint $2\times 2$ blocks pairing permutations of $002$ with $110$ (eigenvalues $\pm 2\tau^3$, contributing $2\tau^3$ per block and $6\tau^3$ for the shell), and symmetrically shell $4\omega$ pairs permutations of $220$ with $112$ (also contributing $6\tau^3$), while shell $3\omega$ splits the six permutations of $012$ into two directed $3$-cycles (eigenvalues $0,\pm 2\sqrt{3}\tau^3$, contributing $4\sqrt{3}\tau^3$; the state $\ket{111}$ has zero difference). Hence $D_{\mathrm{inv}}^{(3)}=(12+4\sqrt{3})\tau^3$, giving optimal equal-prior success probability $\frac{1}{2}$ on 1 or 2 copies and $\frac{1}{2}+(6+2\sqrt{3})\tau^3$ on 3 copies; the simple witness $Y:=(O_{012}-O_{012}^\dagger)/(2i)$ with $O_{012}=\ketbra{120}{012}$ already separates the states via $\Tr(Y\rho^{\otimes 3})=+\tau^3$ versus $\Tr(Y(\rho^{\mathsf T})^{\otimes 3})=-\tau^3$.

\section{Complete Proof of Theorem 3 (\texorpdfstring{$1-1/m\to 1$}{1-1/m -> 1} Separation and Quadratic Correlation Bounds)}
\label{sec:S3}

Let $H_S$ have $m\ge 2$ distinct eigenvalues $\{e_1,\dots,e_m\}$ with $e_{\max}=\max_j e_j$, pick one unit eigenvector $\ket{e_j}\in\HH_{e_j}$ per distinct energy, and set $\ket{+}=m^{-1/2}\sum_{j=1}^m\ket{e_j}$, $P=\ketbra{+}{+}$. For $\eta\in(0,1/4)$,
\[
\rho_\eta=(1-\eta-\eta^2)\ketbra{e_{\max}}{e_{\max}}+\eta P+\frac{\eta^2}{d}I,\qquad
\sigma_\eta=(1-\eta)P+\frac{\eta}{d}I.
\]

\textit{Part 1 (Exact correlated catalysis).}---Both $\rho_\eta,\sigma_\eta>0$ generate the full Bohr-mode group of $H_S$. As $\eta\downarrow 0$, $\Tr(\rho_\eta H_S)\to e_{\max} > \frac{1}{m}\sum_j e_j = \lim_{\eta\downarrow 0}\Tr(\sigma_\eta H_S)$ while $S(\rho_\eta),S(\sigma_\eta)=O(\eta\ln(d/\eta))\to 0$. Hence there exists $\eta_0(H_S,\beta)>0$ such that $F_\beta(\rho_\eta)>F_\beta(\sigma_\eta)$ for all $0<\eta<\eta_0$, and Theorem~2(2) together with Lemma~\ref{lem:exactify} yields exact marginal conversion with arbitrarily small residual correlation $\Dtr(\omega_{SC},\sigma_\eta\otimes c)<\delta$ for every $\delta>0$.

\textit{Part 2 (Strictly uncorrelated lower bound and fixed finite-bath attainment).}---Define the quantum affinity $A(X,Y):=\Tr(\sqrt{X}\sqrt{Y})$, which is multiplicative and nondecreasing under CPTP maps by Lieb's concavity theorem. For any $\eta\in(0,1/4)$ and any covariant $\Phi(\rho_\eta\otimes c)=\sigma'\otimes c$, data processing gives $A(\rho_\eta,\rho_{\eta,t})A(c,c_t)\le A(\sigma',\sigma'_t)A(c,c_t)$. Since $t\mapsto A(c,c_t)=\Tr(\sqrt{c}e^{-itH_C}\sqrt{c}e^{itH_C})$ is entire with $A(c,c)=1>0$, its zeros are isolated; canceling $A(c,c_t)$, extending by continuity, and applying joint concavity yields $A:=A(\sigma',\sigma'_t)\ge A(\rho_\eta,\rho_{\eta,t})\ge (1-\eta-\eta^2)+\eta|\braket{+}{+_t}|^2+\eta^2\ge 1-\eta$ for all $t\in\RR$. Writing $\sigma'-\sigma'_t=\frac{1}{2}\{(\sqrt{\sigma'}-\sqrt{\sigma'_t}),(\sqrt{\sigma'}+\sqrt{\sigma'_t})\}$ and applying Cauchy--Schwarz gives
\[
\|\sigma'-\sigma'_t\|_1 \le \|\sqrt{\sigma'}-\sqrt{\sigma'_t}\|_2\,\|\sqrt{\sigma'}+\sqrt{\sigma'_t}\|_2 = \sqrt{2(1-A)}\sqrt{2(1+A)} = 2\sqrt{1-A^2},
\]
so $\Dtr(\sigma',\sigma'_t)\le\sqrt{2\eta-\eta^2}$. Ces\`aro time-averaging yields $\mathcal{D}(\sigma')=\sum_{j=1}^m\Pi_{e_j}\sigma'\Pi_{e_j}$ with $\Dtr(\sigma',\mathcal{D}(\sigma'))\le\sqrt{2\eta-\eta^2}$ and $\Tr[P\mathcal{D}(\sigma')]\le 1/m$, giving $\Dtr(\sigma',\sigma_\eta)\ge 1-\frac{1}{m}-\eta(1-\frac{1}{d})-\sqrt{2\eta-\eta^2}$.

Conversely, a \emph{fixed} finite bath of $m-1$ thermal qubits achieves $\ketbra{e_{\max}}{e_{\max}}\to\Delta_+:=m^{-1}\sum_{j=1}^m\ketbra{e_j}{e_j}$ exactly without a catalyst: label the $m-1$ lower energies $e_1,\dots,e_{m-1}<e_{\max}$ with gaps $\Delta_j:=e_{\max}-e_j>0$, and sequentially couple $S$ to a fresh thermal qubit of gap $\Delta_j$ (ground population $g_j=(1+e^{-\beta\Delta_j})^{-1}>1/2$) via the energy-conserving rotation between $\ket{e_{\max},0}$ and $\ket{e_j,1}$ with angle $\sin^2\theta_j:=\frac{1}{(m-j+1)g_j}\le 1$. Because $\ket{e_{\max}}$ enters step $j$ with population $(m-j+1)/m$ and $\ket{e_j}$ is empty, step $j$ transfers population exactly $1/m$ into $\ket{e_j}$. By contractivity, applying this fixed finite-bath $\TO$ to $\rho_\eta$ produces a state within $O(\eta)$ of $\Delta_+$, attaining $\lim_{\eta\downarrow 0}\inf\Dtr(\sigma',\sigma_\eta)=\Dtr(\Delta_+,P)=1-1/m$ without a catalyst.

\textit{Part 3 (Quadratic correlation bounds $\Omega(d_C^{-2})$ and $\Omega((\omega/\Lambda)^2)$ via multi-round reuse).}---Define the root fidelity $f(X,Y):=\Tr\sqrt{\sqrt{X}Y\sqrt{X}}$ and characteristic function $\chi_c(t):=\Tr(ce^{-itH_C})$. For any $\eta\in(0,1/4)$ and any covariant channel $\Phi$ on $SC$ with $\epsilon:=\Dtr(\Phi(\rho_\eta\otimes c),\sigma_\eta\otimes c)$ (which equals $\epsilon_{\mathrm{corr}}$ when $\omega_S=\sigma_\eta,\omega_C=c$, and equals $\delta_C$ when $\omega_{SC}=\sigma_\eta\otimes\omega_C$), apply $\Phi$ sequentially to $n$ fresh copies of $\rho_\eta$ without resetting $C$, obtaining the joint output $\Omega_n$ on $S_1\cdots S_n C$. Inserting $\sigma_\eta^{\otimes(k-1)}\otimes c$ at step $k$ and using contractivity and the triangle inequality inductively yields
\[
\Dtr(\Omega_n,\sigma_\eta^{\otimes n}\otimes c) \le \Dtr(\Omega_{n-1},\sigma_\eta^{\otimes(n-1)}\otimes c) + \epsilon \le n\epsilon.
\]
Let $X':=\Omega_n$, $X_0:=\sigma_\eta^{\otimes n}\otimes c$, $Y':=X'_t$, $Y_0:=X_{0,t}$. By Uhlmann's theorem and Bures chord distance $d_B(X,Y)=\sqrt{2(1-f(X,Y))}\le\sqrt{2\Dtr(X,Y)}$, we have $|f(X',Y')-f(X_0,Y_0)|\le d_B(X_0,X')+d_B(Y_0,Y')\le 2\sqrt{2n\epsilon}$. Data processing under the $n$-round covariant channel gives $f(X',Y')\ge f_\rho^n f(c,c_t)$, while multiplicativity gives $f(X_0,Y_0)=f_\sigma^n f(c,c_t)$ (with $f_\rho:=f(\rho_\eta,\rho_{\eta,t})$, $f_\sigma:=f(\sigma_\eta,\sigma_{\eta,t})$). Since $f(c,c_t)\ge |\chi_c(t)|$, we obtain
\begin{equation}
n\epsilon \ge \frac{1}{8}\bigl[(f_\rho^n - f_\sigma^n)_+\bigr]^2 |\chi_c(t)|^2.
\label{eq:S-bures}
\end{equation}
Set $\omega:=e_{\max}-e_{\min}>0$, $\kappa_t:=|\braket{+}{+_t}|$, $x:=1-\kappa_t^2\in[0,1]$, $A:=(1-\eta)^2/2$, $B:=\eta$, and $g_\eta:=(A-B)(1-A)>0$ (for all $\eta\in(0,1/4)$). Exact $2\times 2$ fidelity on $\operatorname{span}\{\ket{+},\ket{+_t}\}$ yields $f_\sigma=(d-2)\frac{\eta}{d}+\sqrt{(1-\eta+\frac{2\eta}{d})^2-(1-\eta)^2 x}\le 1-Ax$, while joint concavity gives $f_\rho\ge 1-Bx$. For $x>0$, choose $n:=\lceil 1/x\rceil$ (so $nx\ge 1$, $(n-1)x\le 1$, and $1/n\ge x/2$). By the power-difference inequality and Bernoulli's inequality,
\[
f_\rho^n - f_\sigma^n \ge (1-Bx)^n - (1-Ax)^n \ge n(A-B)x(1-Ax)^{n-1} \ge (A-B)(1-A) = g_\eta.
\]
Using $x=1-\kappa_t^2\ge \frac{2}{m^2}(1-\cos\omega t)$, Eq.~\eqref{eq:S-bures} yields for all $t\in\RR$
\begin{equation}
\epsilon \ge \frac{g_\eta^2}{16}\,x\,|\chi_c(t)|^2 \ge \frac{g_\eta^2}{8m^2}(1-\cos\omega t)|\chi_c(t)|^2.
\label{eq:S-quad-core}
\end{equation}

For dimension $d_C$, set $M:=\sup_{t\in\RR}(1-\cos\omega t)|\chi_c(t)|^2$. Merging degenerate catalyst energies ($p_E:=\Tr(\Pi_E c)$, at most $d_C$ distinct energies), the long-time Bohr mean of $|\chi_c(t)|^2$ equals $\sum_E p_E^2\ge 1/d_C$ for arbitrary (even incommensurate) catalyst spectra. Because $|\chi_c(t)|^2\le\min\{1,M/(1-\cos\omega t)\}$ is bounded by a $2\pi$-periodic continuous function of $\theta=\omega t$ (taking value $1$ at $\theta=0$ by continuity),
\begin{align*}
\frac{1}{d_C} &\le \lim_{T\to\infty}\frac{1}{2T}\int_{-T}^{T}|\chi_c(t)|^2\,dt \le \frac{1}{2\pi}\int_{-\pi}^{\pi}\min\!\left(1,\frac{M}{1-\cos\theta}\right)d\theta \\
&\le \frac{1}{2d_C}+\frac{M}{\pi}\cot\!\left(\frac{\pi}{4d_C}\right) \le \frac{1}{2d_C}+\frac{4d_C M}{\pi^2},
\end{align*}
splitting the integral at $|\theta|=\pi/(2d_C)$. Hence $M\ge\pi^2/(8d_C^2)$, and Eq.~\eqref{eq:S-quad-core} yields
\[
\epsilon \ge \frac{\pi^2 g_\eta^2}{64\,m^2 d_C^2}.
\]
Furthermore, retaining all $m(m-1)$ ordered pairs of distinct energy levels (counting repeated gaps with multiplicity) yields an $m$-independent dimension bound: setting $a:=(m-1)/m$, $x(t)=a\,\mathbb{E}_{i\neq j}[1-\cos((e_i-e_j)t)]$, and $M_x:=\sup_{t\in\RR}x(t)|\chi_c(t)|^2$, combining $|\chi_c|^2\le 1$ with $x|\chi_c|^2\le M_x$ gives $(M_x+x)|\chi_c|^2\le 2M_x$, so convexity of $u\mapsto 2M_x/(M_x+u)$ yields $|\chi_c(t)|^2\le \mathbb{E}_{i\neq j}\frac{2M_x}{M_x+a[1-\cos((e_i-e_j)t)]}$. Taking the long-time mean termwise via $\frac{1}{2\pi}\int_{-\pi}^{\pi}(b-a\cos\theta)^{-1}d\theta=(b^2-a^2)^{-1/2}$ ($b=M_x+a$) gives $1/d_C\le 2\sqrt{M_x/(M_x+2a)}$, hence $M_x\ge 2a/(4d_C^2-1)$ and by Eq.~\eqref{eq:S-quad-core},
\[
\epsilon \ge \frac{g_\eta^2}{8(4d_C^2-1)}\frac{m-1}{m} \ge \frac{g_\eta^2}{64\,d_C^2},
\]
which does not decay as $m\to\infty$. (Note that these are conditional lower bounds for exact-marginal protocols: writing $\rho_\eta=(1-\eta)\tau_0+\eta P$ with block-diagonal $\tau_0$ and using energy-pinching $c\preceq d_C\mathcal{D}_C(c)$ gives $1-\eta+\eta/d=\Tr(P\sigma_\eta)\le (1-\eta)d_C/m+\eta$, so no feasible exact sequence exists as $m\to\infty$ at fixed $d_C$ and $\eta$.)

For any bandwidth $\Lambda\ge 0$, shifting $H_C$ to $[-\Lambda/2,\Lambda/2]$ gives $\Re\chi_c(t)\ge\cos(\Lambda|t|/2)$ for $|t|\Lambda\le\pi$; evaluating Eq.~\eqref{eq:S-quad-core} at $t_*:=1/\max\{\omega,\Lambda\}$ ensures $\Lambda t_*\le 1$ and $|\chi_c(t_*)|\ge\cos(1/2)$. Retaining all ordered pairs of distinct energy levels (counting repeated gaps with multiplicity) in $x(t_*)=\frac{1}{m^2}\sum_{i,j}[1-\cos((e_i-e_j)t_*)]$ and using $|(e_i-e_j)t_*|\le\omega/\max\{\omega,\Lambda\}\le 1$ together with $1-\cos u\ge(1-\cos 1)u^2$ for $|u|\le 1$ gives $x(t_*)\ge 2(1-\cos 1)\operatorname{Var}_+(H_S)\,t_*^2$, where $\operatorname{Var}_+(H_S):=\bra{+}H_S^2\ket{+}-\bra{+}H_S\ket{+}^2=\frac{1}{2m^2}\sum_{i,j}(e_i-e_j)^2\ge\frac{\omega^2}{2m}$ (since for any mean $\mu$, $(e_{\min}-\mu)^2+(e_{\max}-\mu)^2\ge\omega^2/2$). Hence Eq.~\eqref{eq:S-quad-core} yields
\[
\epsilon \ge \frac{g_\eta^2\cos^2(1/2)(1-\cos 1)}{8}\,\frac{\operatorname{Var}_+(H_S)}{\max\{\omega,\Lambda\}^2} \ge \frac{g_\eta^2\cos^2(1/2)(1-\cos 1)}{16\,m}\,\frac{\omega^2}{\max\{\omega,\Lambda\}^2},
\]
which is strictly positive for every $\Lambda\ge 0$ (including $\Lambda=0$, with no cosine zeros) and scales as $\Omega((\omega/\Lambda)^2)$ as $\Lambda\to\infty$. For equally spaced spectra, $\operatorname{Var}_+(H_S)=\frac{m+1}{12(m-1)}\omega^2\ge\omega^2/12$, yielding the uniform lower-bound prefactor $\frac{g_\eta^2\cos^2(1/2)(1-\cos 1)}{96}\frac{\omega^2}{\max\{\omega,\Lambda\}^2}$ independent of $m$. Keeping only the extremal gap gives the complementary single-gap bound $\epsilon\ge\frac{g_\eta^2\cos^2(1/2)}{8m^2}[1-\cos(\omega/\max\{\omega,\Lambda\})]$.

\section{Exact vs.\ Approximate Catalyst-Return Boundary}
\label{sec:S4}

\textit{Part (i): Unbounded-resource $N$-slot SWAP.}---Set $\Delta_S:=\max\spec(H_S)-\min\spec(H_S)$. Given arbitrary $\rho,\sigma$ on $(H_S,\beta)$ and $N\ge 1$, take $C=C_1\otimes\cdots\otimes C_N\otimes F$ with $H_{C_j}=H_S$, $H_F=0$ ($d_C=Nd^N$, $\Lambda=N\Delta_S$), and $c_N=\frac{1}{N}\sum_{k=1}^N \rho^{\otimes(k-1)}\otimes\sigma^{\otimes(N-k+1)}\otimes\ketbra{k}{k}_F$. Swapping $S$ with $C_k$ controlled on $\ket{k}_F$ and updating $k\mapsto 1+(k\bmod N)$ strictly commutes with $H_S+H_C$ (no bath required) and outputs $\sigma\otimes c'_N$ with $c'_N-c_N=\frac{1}{N}(\rho^{\otimes N}-\sigma^{\otimes N})\otimes\ketbra{1}{1}_F$, hence $\delta_C\le 1/N$.

\textit{Part (ii): Bounded-resource constraints and fixed-$d_C$ Bohr-block stability.}---For any finite-bath $\TO$ producing $\omega_{SC}$ with $\delta_C=\Dtr(\omega_C,c)$, data processing of relative entropy and $I(S:C)_\omega\ge 0$ give
\[
F_\beta(\omega_S)-F_\beta(\rho) \le F_\beta(c)-F_\beta(\omega_C) = \Tr\bigl[H_C(c-\omega_C)\bigr] + \beta^{-1}\bigl[S(\omega_C)-S(c)\bigr].
\]
Shifting $H_C$ so $\spec(H_C)\subseteq[0,\Lambda]$ gives $\|H_C-\frac{\Lambda}{2}I\|_\infty\le\Lambda/2$, hence $\Tr[H_C(c-\omega_C)]\le\Lambda\delta_C$. For $d_C\ge 2$, Audenaert--Fannes continuity gives $|S(\omega_C)-S(c)|\le h(\tilde\delta_C)+\tilde\delta_C\ln(d_C-1)$, where $h(x):=-x\ln x-(1-x)\ln(1-x)$ and $\tilde\delta_C:=\min(\delta_C,1-1/d_C)$. Moreover, for the Theorem~3 family $\rho_\eta\to\sigma_\eta$ with exact system output $\omega_S=\sigma_\eta$ and factorized $\omega_{SC}=\sigma_\eta\otimes\omega_C$, we have $\epsilon=\Dtr(\sigma_\eta\otimes\omega_C,\sigma_\eta\otimes c)=\delta_C$, so the proof in Sec.~\ref{sec:S3} Part~3 directly yields $\delta_C\ge \frac{g_\eta^2}{8(4d_C^2-1)}\frac{m-1}{m}\ge\frac{g_\eta^2}{64d_C^2}$ and $\delta_C\ge \frac{g_\eta^2\cos^2(1/2)(1-\cos 1)}{8}\frac{\operatorname{Var}_+(H_S)}{\max\{\omega,\Lambda\}^2}$.

Finally, fix $(\rho,H_S)$ and catalyst dimension $d_C$ (without bounding $\Lambda$), and consider any sequence of covariant protocols $(\Phi_n, H_{C,n}, c_n)$ with $\delta_{C,n}=\Dtr(\omega_{C,n},c_n)\to 0$. Identifying the energy eigenbasis of each $H_{C,n}$ with a common abstract basis of $\CC^{d_C}$ and writing $h_u^{(n)}$ for the total $SC$ energy of product basis state $\ket{u}$, covariance of $\Phi_n$ is equivalent to the selection rule $\bra{u}\Phi_n(\ketbra{v}{v'})\ket{u'}\neq 0 \implies h_u^{(n)}-h_{u'}^{(n)}=h_v^{(n)}-h_{v'}^{(n)}$. Because the finite set of $(d\,d_C)^2$ ordered pairs $(u,u')$ admits only finitely many equal-frequency partitions, every sequence has a subsequence with a constant equal-frequency partition, realized by a single fixed representative Hamiltonian $\widetilde H_C$; every $\Phi_n$ along the subsequence is covariant with respect to $\widetilde H_C$. By compactness of density matrices and CPTP maps at fixed $(d,d_C)$, passing to a convergent subsequence $(\Phi_n,c_n)\to(\Phi_\infty,c_\infty)$ yields a $\widetilde H_C$-covariant channel with exact return $\Tr_S\Phi_\infty(\rho\otimes c_\infty)=c_\infty$. Theorem~1 forces every forbidden Bohr block $\Pi_a\omega_{S,\infty}\Pi_b$ ($E_a-E_b\notin C(\rho)$) to vanish. Since this holds for every sequence of time-translation-covariant protocols with $\delta_{C,n}\to 0$, convergence is uniform over all time-translation-covariant $(H_C,c,\Phi)$ at fixed $(H_S,\rho,d_C)$:
\[
\lim_{\delta_C\downarrow 0}\;\sup_{\substack{\dim\HH_C=d_C,\; H_C,\; c,\; \Phi\text{ cov.}\\ \Dtr(\omega_C,c)\le\delta_C}}\|\Pi_a\omega_S\Pi_b\|_1 = 0 \qquad \bigl(E_a-E_b\notin C(\rho)\bigr).
\]

\section{Support-Stabilizer Preservation Beyond Full-Rank Targets}
\label{sec:S5}

We prove the independent support-stabilizer conservation law (Eq.~(6) of the main text), which applies to rank-deficient targets under any exact $G$-covariant catalytic CPTP map (including both finite-bath $\TO$ and covariant Gibbs-preserving maps). For continuous time translations $t\mapsto e^{-itH_S}$, passing to the compact connected closure torus $G_{SC}:=\overline{\{(e^{-itH_S},e^{-itH_C}):t\in\RR\}}$ inside $U(\HH_S)\times U(\HH_C)$ yields $G_{SC}^\circ=G_{SC}$.

\begin{proposition}[Support-stabilizer preservation]
\label{prop:S-supp-stab}
Let $G$ be a compact Lie group with identity component $G^\circ$, and let $\Phi$ be any $G$-covariant CPTP map on $SC$ achieving $\Phi(\rho\otimes c)=\omega_{SC}$ with exact catalyst marginal return $\omega_C=c$ and system output $\omega_S=\sigma$. Let $P_\rho,P_\sigma$ be the orthogonal projectors onto $\supp\rho,\supp\sigma$. Then
\begin{equation}
\Stab_{G^\circ}(P_\rho) \;\subseteq\; \Stab_{G^\circ}(P_\sigma).
\label{eq:S-supp-stab}
\end{equation}
\end{proposition}

\begin{proof}
Set $\tilde\rho:=P_\rho/\rank\rho$, so $\Stab_{G^\circ}(\tilde\rho)=\Stab_{G^\circ}(P_\rho)$ and $\lambda_-\tilde\rho\preceq\rho\preceq\lambda_+\tilde\rho$ ($0<\lambda_-\le\lambda_+$). The induced catalyst channel $\widetilde T_e(x):=\Tr_S[\Phi(\tilde\rho\otimes x)]$ satisfies $\lambda_-\widetilde T_e\preceq T_e\preceq\lambda_+\widetilde T_e$, preserving $S_c:=\supp c$.

Form the Ces\`aro averages $c_N:=\frac{1}{N}\sum_{n=0}^{N-1}\widetilde T_e^n(c)$ on finite-dimensional $S_c$; by compactness, a convergent subsequence yields $c_0=\lim_k c_{N_k}$ with $\widetilde T_e(c_0)=c_0$ and $V:=\supp c_0\subseteq S_c$. Let $P_0$ project onto $V$ and $Q_0:=P_{S_c}-P_0$.

Since $V$ is $\widetilde T_e$-invariant and $T_e\preceq\lambda_+\widetilde T_e$, $V$ is $T_e$-invariant, so $(T_e|_{S_c})^\dagger(P_0)\succeq P_0$ on $S_c$; faithfulness of $c|_{S_c}>0$ with $T_e(c)=c$ forces $(T_e|_{S_c})^\dagger(P_0)=P_0$ on $S_c$. Applying $\lambda_-\widetilde T_e\preceq T_e$ to $P_0$ gives $0\preceq\lambda_-(\widetilde T_e|_{S_c})^\dagger(P_0)\preceq(T_e|_{S_c})^\dagger(P_0)=P_0$, so $(\widetilde T_e|_{S_c})^\dagger(P_0)$ vanishes on $Q_0$; combined with $\widetilde T_e$-invariance of $V$ (which gives $(\widetilde T_e|_{S_c})^\dagger(P_0)\succeq P_0$ and $\preceq P_{S_c}$), this forces $(\widetilde T_e|_{S_c})^\dagger(P_0)=P_0$ and hence $(\widetilde T_e|_{S_c})^\dagger(Q_0)=Q_0$ on $S_c$. Therefore $0=\Tr(Q_0 c_0)=\lim_k\Tr(Q_0 c_{N_k})=\Tr(Q_0 c)$, forcing $Q_0=0$ and $\supp c_0=\supp c$.

Because $\supp c_0=\supp c$ is finite-dimensional, there exist $0<\mu_-\le\mu_+$ such that $\mu_- c\preceq c_0\preceq\mu_+ c$. Tensoring with $\lambda_+^{-1}\rho\preceq\tilde\rho\preceq\lambda_-^{-1}\rho$ and applying $\Tr_C\circ\Phi$ yields
\[
\frac{\mu_-}{\lambda_+}\,\sigma \;\preceq\; \widetilde\omega_S := \Tr_C\Phi(\tilde\rho\otimes c_0) \;\preceq\; \frac{\mu_+}{\lambda_-}\,\sigma \implies P_{\widetilde\omega_S} = P_\sigma.
\]
Applying Theorem~1 to $\tilde\rho\otimes c_0\mapsto\Phi(\tilde\rho\otimes c_0)$ (exact return $\widetilde T_e(c_0)=c_0$) yields $\Stab_{G^\circ}(P_\rho)=\Stab_{G^\circ}(\tilde\rho)\subseteq\Stab_{G^\circ}(\widetilde\omega_S)\subseteq\Stab_{G^\circ}(P_\sigma)$.
\end{proof}

\begin{example}[All-temperature rank-$2\to 2$ and strictly nested rank-increasing $2\to 3$ separations]
\label{ex:S-supp-stab}
On $H_S=\omega\,\mathrm{diag}(0,1,2,3)$ ($\omega>0$), define $\ket{\pm_{ij}}:=(\ket{i}\pm\ket{j})/\sqrt{2}$, $\ket{p}:=\ket{+_{02}}$, $\ket{q}:=\ket{+_{13}}$, $\ket{u}:=(\ket{0}+\ket{1}-\ket{2}-\ket{3})/2$, and $\ket{w}:=U_S(\pi/\omega)\ket{u}=(\ket{0}-\ket{1}-\ket{2}+\ket{3})/2$ (an orthonormal basis), and consider the rank-2 source
\[
\rho=\frac{1}{3}\ketbra{p}{p}+\frac{2}{3}\ketbra{q}{q}+\frac{1}{10}\bigl(\ketbra{p}{q}+\ketbra{q}{p}\bigr)
\]
(eigenvalues $\frac{1}{2}\pm\frac{\sqrt{34}}{30}$, $\Tr(H_S\rho)=\frac{5}{3}\omega$, $S(\rho)\approx 0.6156$, $\rho_{01}=1/20$) together with the rank-2 target $\sigma=\frac{1}{2}\ketbra{+_{01}}{+_{01}}+\frac{1}{2}\ketbra{2}{2}$ ($\Tr(H_S\sigma)=\frac{5}{4}\omega$, $S(\sigma)=\ln 2$) and the \emph{strictly nested, rank-increasing} rank-3 target
\[
\sigma_\star=\frac{P_\rho+\ketbra{u}{u}}{3}=\frac{I-\ketbra{w}{w}}{3}
\]
($\Tr(H_S\sigma_\star)=\frac{3}{2}\omega<\frac{5}{3}\omega$, $S(\sigma_\star)=\ln 3>S(\rho)$, $(\sigma_\star)_{01}=1/12$). All three states generate the full Bohr-mode group $\omega\ZZ$, and $F_\beta(\rho)>F_\beta(\sigma),F_\beta(\sigma_\star)$ for \emph{every} $\beta\in(0,\infty)$, so both targets can be approached to arbitrary accuracy by finite-bath thermal operations with exact correlated catalyst return [Theorem~2(1)]. Moreover, $P_\rho\preceq P_{\sigma_\star}$ with strict rank increase ($2\to 3$) and diagonal support weights increasing from $\mathrm{diag}(P_\rho)=(1/2,1/2,1/2,1/2)$ to $\mathrm{diag}(P_{\sigma_\star})=(3/4,3/4,3/4,3/4)$; in particular, even the identity unitary $U=I$ satisfies global support inclusion $U(\supp\rho\otimes R)\subseteq\supp\sigma_\star\otimes R$ for every auxiliary support $R$. Yet $U_S(\pi/\omega)=\mathrm{diag}(1,-1,1,-1)$ fixes $P_\rho$ while mapping $\ket{u}\mapsto\ket{w}\perp\supp\sigma_\star$ (and $\ket{+_{01}}\mapsto\ket{-_{01}}\perp\supp\sigma$), failing to preserve either target support and hence forbidding exact conversion $\rho\to\sigma$ and $\rho\to\sigma_\star$ under any finite-dimensional time-translation-covariant catalytic CPTP map by Proposition~\ref{prop:S-supp-stab}.
\end{example}